%% file: main.tex
\documentclass[pdflatex,sn-mathphys-num]{sn-jnl}

\input{common}
\usepackage{bibunits}
\usepackage{appendix}

\renewcommand{\figroot}{}

\newcommand{\extref}[1]{\cref{#1}}

\defaultbibliographystyle{sn-mathphys-num} \defaultbibliography{refs}

\begin{document}

\title{Solving Large-Scale Production Scheduling Tasks \\ with a Coherent Ising Machine}
\input{authors}
\abstract{\input{abstract}}
\maketitle

\begin{bibunit}
\input{body}
\section*{Acknowledgements}
\input{acknowledgements}
\FloatBarrier
\putbib
\end{bibunit}

\clearpage
\numberwithin{equation}{section}
\setcounter{section}{0}
\setcounter{subsection}{0}
\setcounter{subsubsection}{0}
\setcounter{figure}{0}
\setcounter{table}{0}
\setcounter{equation}{0}
\newcommand{\appsection}[1]{\section{#1}}
\renewcommand{\bibsection}{\section*{References for Appendices}}

\begin{appendices}
\counterwithin*{figure}{section}
\counterwithin*{table}{section}
\begin{bibunit}
\appendixpage
\input{appendix}
\FloatBarrier
\putbib
\end{bibunit}
\end{appendices}

\end{document}

%% file: common.tex
\usepackage{graphicx}%
\usepackage{multirow}%
\usepackage{amsmath,amssymb,amsfonts}%
\usepackage{amsthm}%
\usepackage{mathrsfs}%
\usepackage[title]{appendix}%
\usepackage{xcolor}%
\usepackage{textcomp}%
\usepackage{manyfoot}%
\usepackage{booktabs,makecell}%
\usepackage{algorithm}%
\usepackage{algorithmicx}%
\usepackage{algpseudocode}%
\usepackage{listings}%
\usepackage{placeins}%
\usepackage{xspace}%
\usepackage{siunitx}
\usepackage{subcaption}
\usepackage[acronym]{glossaries}\glsdisablehyper
\usepackage{hyperref}
\usepackage[capitalize]{cleveref}
\usepackage{xr}

\providecommand{\figroot}{figs/}
\makeatletter
\let\originalincludegraphics\includegraphics
\renewcommand{\includegraphics}[2][]{%
    \filename@parse{#2}%
    \edef\resolvedgraphic{\figroot\filename@base.\filename@ext}%
    \originalincludegraphics[#1]{\resolvedgraphic}%
}
\makeatother

\DeclareMathOperator*{\argmin}{arg\,min}

\newacronym{PAS}{PAS}{Production Assignment and Scheduling}
\newacronym{CIM}{CIM}{Coherent Ising Machine}
\newacronym{QCBO}{QCBO}{Quadratic Constrained Binary Optimization}
\newacronym{QUBO}{QUBO}{Quadratic Unconstrained Binary Optimization}
\newacronym{SA}{SA}{Simulated Annealing}
\newacronym{MICP}{MICP}{Mixed Integer Convex Program}
\newacronym{ABS}{ABS}{Adaptive Bulk Search}
\newacronym{DOPO}{DOPO}{Degenerate Optical Parametric Oscillator}
\newacronym{PSA}{PSA}{Phase-Sensitive Amplifier}
\newacronym{PS}{PS}{Phase Shifter}
\newacronym{BPF}{BPF}{Band-Pass Filter}
\newacronym{FPGA}{FPGA}{Field Programmable Gate Array}
\newacronym{VRP}{VRP}{Vehicle Routing Problem}

\newcommand{\ie}{i.e.\xspace}

%% file: authors.tex
\author*[1]{\fnm{Raoul} \sur{Heese}}\email{raoul.heese@nttdata.com}

\author[2]{\fnm{Abhishek} \sur{Awasthi}}\email{abhishek.awasthi@basf.com}

\author[3]{\fnm{Toshimori} \sur{Honjo}}\email{toshimori.honjo@ntt.com}

\author[3]{\fnm{Kensuke} \sur{Inaba}}\email{kensuke.inaba@ntt.com}

\author[3]{\fnm{Hiroki} \sur{Takesue}}\email{hiroki.takesue@ntt.com}

\affil[1]{\orgname{NTT DATA Deutschland SE}, \orgaddress{\street{Hans-D{\"o}llgast Stra{\ss}e 26}, \postcode{80807} \city{Munich}, \state{Bavaria}, \country{Germany}}}

\affil[2]{\orgname{BASF Digital Solutions GmbH}, \orgaddress{\street{Pfalzgrafenstraße 1}, \postcode{67061} \city{Ludwigshafen am Rhein}, \state{Rhineland-Palatinate}, \country{Germany}}}

\affil[3]{\orgdiv{Basic Research Laboratories}, \orgname{NTT, Inc.}, \orgaddress{\street{3-1 Morinosato Wakamiya}, \city{Atsugi}, \state{Kanagawa} \postcode{243-0198}, \country{Japan}}}

%% file: abstract.tex
\Gls{PAS} combines machine assignment, job sequencing, setup-time minimization, load balancing, and process-value maximization. We investigate a \num{50256}-spin \gls{CIM} with a tailored Ising formulation and lightweight feasibility-restoring postprocessing, benchmarking the physical workflow against a simulated \gls{CIM}, \gls{ABS}, and Gurobi on synthetic instances with up to \num{275} jobs and \num{55} machines. At matched solver-workflow time, the physical \gls{CIM} obtains lower objective values for larger instances when a feasible Gurobi incumbent is available, while Gurobi is competitive or superior on smaller instances. At intermediate scales, this is mainly a time-to-target advantage: Gurobi often matches or improves the \gls{CIM} solutions with additional runtime. For the largest instances, Gurobi does not attain the \gls{CIM} solution quality within three hours. Our results demonstrate an end-to-end workflow in which problem modeling, coefficient representation, and feasibility restoration are integral components for applying physical energy-based optimization to constrained application problems.

%% file: body.tex
\section{Introduction} \label{sec:introduction}

Production scheduling is a central optimization task in process industries, where production jobs must be assigned to compatible production units and sequenced under operational constraints. Sequence-dependent setup times are particularly relevant in industrial settings, because the cost of processing a job then depends on the preceding job and must be considered jointly with scheduling decisions~\cite{allahverdi2015,agnetis2025}. In industrial settings, such scheduling problems are rarely solved only once. Planners often need to evaluate many scenarios, react to changing demand or plant conditions, and obtain high-quality feasible schedules within limited decision time. This makes production scheduling a relevant testbed for emerging optimization hardware: practical value is determined by the right balance between solution quality and solver runtime.

In this work, we study the NP-hard \gls{PAS} use case introduced by BASF~\cite{awasthi2024}, where jobs must be sequenced on machines in an optimal way. The optimization objective combines maximization of process values, minimization of setup times, and balancing machine utilization. The coupling between assignment, sequencing, and load balancing makes the problem a challenging combinatorial optimization benchmark. In Ref.~\cite{awasthi2024}, a quantum-classical optimization workflow based on the D-Wave Hybrid solver was benchmarked on the \gls{PAS} use case against Gurobi~\cite{gurobi2026}. That work formulated the problem as a \gls{QCBO} for D-Wave Hybrid and a \gls{MICP} for Gurobi. The benchmark reported competitive performance of D-Wave Hybrid on instances up to approximately \num{150000} variables. However, the D-Wave solver is a proprietary quantum-classical solver, and the study therefore addresses the performance of that black-box workflow rather than the isolated behavior of a different class of physical Ising optimizer.

Building on the previous D-Wave benchmark, this work evaluates whether the \num{50256}-spin NTT \gls{CIM} can produce competitive feasible schedules for the same \gls{PAS} use case family. A \gls{CIM} is an optical optimizer for Ising problems~\cite{marandi2014,inagaki2016,mcmahon2016,yamamoto2017}. We develop a \gls{CIM}-oriented Ising representation for the \gls{PAS} problem with symmetric job-sequence encodings, energy-landscape reshaping, coefficient scaling, and auxiliary spins to eliminate magnetic-field terms. Furthermore, we develop a transparent workflow consisting of hardware runs and a classical postprocessing step utilizing a lightweight repair heuristic. We evaluate the results from the physical \gls{CIM} against a simulated \gls{CIM}, \gls{ABS}~\cite{nakano2023,nakano2025}, and Gurobi. The instance data for this work are synthetically generated to create problems ranging from six jobs and two machines up to \num{275} jobs and \num{55} machines. Application-motivated \gls{PAS} instances over a broad range of sizes enable the exploration of different complexity regimes while retaining the structure of the underlying scheduling problem. Systematically generated artificial instances have already been proposed as a means of benchmarking Ising hardware and solvers across different problem scales and instance characteristics in Ref.~\cite{stroev2024}. 

Ising machines provide specialized hardware for combinatorial optimization by mapping an objective function to the energy of an Ising model and exploiting physical dynamics to search for low-energy states~\cite{mohseni2022}. \Glspl{CIM} are a photonic realization of this approach. Early experimental systems demonstrated programmable, all-to-all coupled optimization with networks of optical parametric oscillators~\cite{marandi2014,inagaki2016,mcmahon2016,yamamoto2017}. Comparative experiments with a quantum annealer have further shown that architectural properties such as connectivity can substantially affect the observed performance of physical Ising solvers~\cite{hamerly2019}. Subsequent \gls{CIM} systems increased the problem scale to \num{100000} spins~\cite{honjo2021}, while more recent experiments have demonstrated large-scale optimization of Maximum Independent Set problems~\cite{takesue2025}. Related studies include benchmarking of simulated \glspl{CIM}~\cite{sankar2024} and \gls{CIM}-inspired algorithms~\cite{leleu2021}. 

At the hardware level, physical Ising machines have also been applied to optimization problems beyond canonical graph benchmarks. These include traveling-salesman and wireless channel-assignment problems~\cite{hasegawa2021}, as well as real-world traffic optimization~\cite{hu2026}. Among these practical optimization domains, production scheduling represents a growing application area for Ising and annealing machines~\cite{werner2026}. Quantum annealing has been investigated for job-shop scheduling since early formulations of the problem as a time-indexed \gls{QUBO}~\cite{venturelli2016}, with subsequent studies highlighting the influence of the hardware embedding and the computational cost of the complete solver pipeline~\cite{carugno2022}. Hybrid quantum-annealing approaches have also been investigated for flexible job-shop scheduling in manufacturing~\cite{schworm2023}, while more recent work has explored \gls{CIM}-based formulations for the same problem class~\cite{fu2025}. Related studies have combined quantum annealing with column generation for parallel-machine scheduling with sequence-dependent setup times~\cite{armas2025} and employed a physical optical \gls{CIM} as the scheduling component of a decomposition method for a no-wait flow-shop scheduling and location problem~\cite{zhang2026}. These works demonstrate growing interest in applying energy-based physical solvers to production scheduling. They differ, however, in problem structure and scale from the \gls{PAS} use case considered here. In particular, the \gls{PAS} use case jointly determines eligible machine assignments and machine-wise job sequences while optimizing sequence-dependent setup times, processing-load balance, and machine-dependent process values, and it is evaluated on a large-scale physical \gls{CIM} together with classical and simulated baselines. 

A recurring theme in physical Ising optimization is that performance depends not only on the nominal problem size, but also on how the problem is represented on the device. Finite numerical resolution in optical feedback can alter the effective Ising Hamiltonian and solver performance~\cite{sevenants2025}. More generally, limited coefficient precision and a large coefficient dynamic range can degrade the representation of an Ising problem on physical optimization hardware~\cite{muecke2023,ohno2026}, motivating transformations that reduce the required coefficient bit width or dynamic range~\cite{karimi2019,berwald2022,oku2022,radons2026}. External-field terms arising in realistic optimization mappings require similar care. In constrained formulations, \gls{QUBO}-to-Ising transformations can produce strong field terms, as demonstrated for one-hot constrained combinatorial clustering~\cite{kumagai2025}. Earlier work demonstrated that external fields can be directly realized in measurement-feedback \glspl{CIM} by incorporating field-dependent terms into the feedback signal~\cite{takesue2020}. Alternatively, external fields can be represented using auxiliary-spin constructions, which have been demonstrated experimentally on large-scale \gls{CIM} hardware~\cite{takesue2025}. Recent work has further compared different approaches for incorporating external fields in analog Ising machines~\cite{deprins2025}.

For constrained optimization problems, postprocessing and feasibility restoration can form an important part of the practical Ising-machine workflow~\cite{ohno2024}. This is also the case in the present work, where raw \gls{CIM} solutions are converted into feasible \gls{PAS} schedules by a lightweight repair heuristic designed to preserve the assignment and sequencing information contained in the solver output. Hence, benchmarking stochastic physical optimizers requires accounting for computational overheads associated with the complete solver workflow, not only the physical evolution in isolation~\cite{bernalneira2025}. The present work follows this solver-aware perspective by evaluating the complete \gls{CIM} workflow, including the hardware-oriented formulation, coefficient representation, hardware sampling, and classical feasibility restoration.

Specifically, we develop a \gls{CIM}-oriented formulation of the \gls{PAS} problem and evaluate it experimentally on a large-scale physical \gls{CIM} across a broad range of problem instances. We benchmark the resulting workflow against a simulated \gls{CIM}, \gls{ABS}, and Gurobi in terms of solution quality and runtime. The comparison identifies a regime of larger problem instances in which the \gls{CIM} workflow is competitive within the considered runtime budget. By comparing the physical and simulated \gls{CIM} results and assessing the effect of feasibility restoration, we further characterize their role in the complete workflow.

\section{Methods} \label{sec:methods}

This section describes the methodological framework used for the benchmark. We first introduce the \gls{PAS} problem and the considered benchmark instances, followed by the \gls{CIM} hardware and the optimization models used for the different solvers. We then describe the \gls{CIM} workflow, the classical and simulated baselines, and the benchmark protocol used for their comparison.

\subsection{Production Assignment and Scheduling Problem} \label{sec:pas}

Let $\mathcal{J}:=\{1,\dots,J\}$ be the set of $J$ jobs and $\mathcal{M}:=\{1,\dots,M\}$ the set of $M$ machines. Each job $j \in \mathcal{J}$ can only be processed on a subset of eligible machines $\mathcal{E}_j \subseteq \mathcal{M}$ and must be assigned to exactly one machine $m \in \mathcal{E}_j$. Each machine can process only a single job at a time; therefore, the assigned jobs must be sequenced. A feasible \gls{PAS} schedule defines both the assignment of jobs to machines and the processing order of the jobs on each machine.

Each job is associated with a processing time. The processing time of job $j$ (on any machine) is denoted by $p_j \in \mathbb{N}$. Moreover, processing a sequence of jobs requires a setup time for each transition between any two consecutive jobs. The setup time for a transition from job $i \in \mathcal{J}$ to job $j \in \mathcal{J}$ (on any machine) is denoted by $s_{i,j} \in \mathbb{N}$. Each job is also associated with a machine-dependent process value, which represents the profit for this particular assignment. The process value for processing job $j$ on machine $m$ is denoted by $v_{j,m} \in \mathbb{N}$.

The optimization objective contains three equally-weighted components:
\begin{enumerate}
    \item Minimize the sum of setup times to promote an efficient use of machines.
    \item Minimize the sum of squared total processing loads per machine to encourage balanced loads.
    \item Maximize the sum of process values for a profit-oriented machine utilization.
\end{enumerate}
All instance parameters $p_j$, $s_{i,j}$, and $v_{j,m}$ are dimensionless benchmark coefficients. The terms processing time, setup time, and process value describe their semantic roles in the use case, but no physical units are assigned to these quantities. Consequently, the scalarized objective is dimensionless and the three objective components are combined with unit weights.

We create \num{189} artificial \gls{PAS} instances for hand-picked numbers of machines and jobs ranging from $J=\num{6}$ and $M=\num{2}$ to $J=\num{275}$ and $M=\num{55}$ with randomized parameters. For this purpose, we define two value ranges: for \num{144} instances, the parameters are drawn from a range of small values, whereas for the remaining \num{45} instances, they are drawn from a range of large values. This creates two classes of instances, which we refer to as \emph{small-value instances} and \emph{large-value instances}. The terms small-value and large-value therefore refer to the parameter ranges and not to the number of jobs, machines, or optimization variables.

\begin{figure}[ht!]
	\centering
	\includegraphics[]{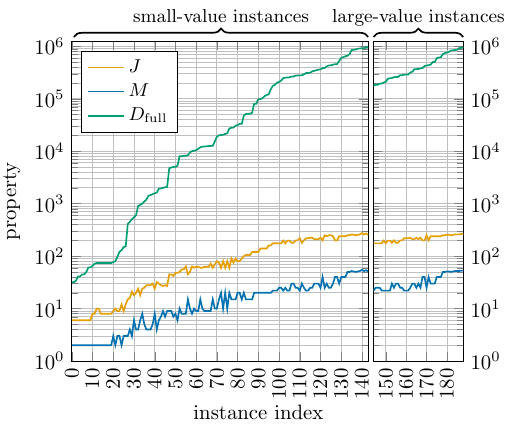}
	\caption{Properties for each instance when sorted by the unique instance index: number of jobs $J$, number of machines $M$, and number of optimization variables $D_{\mathrm{full}}$, \cref{eqn:D:full}.}
	\label{fig:instances}
\end{figure}

Each instance is uniquely identifiable by an index ranging from \num{0} to \num{188}, where larger indices (within each class) indicate a larger encoded problem size. An overview of all considered \num{189} instance properties is shown in \cref{fig:instances}. Further details on the \gls{PAS} problem are provided in \extref{app:pas}. These include a graph representation of the instance structure, the relation of the problem to the \gls{VRP}, and the randomized procedure used to generate the benchmark instances.

\subsection{Coherent Ising Machine Hardware} \label{sec:cim}

The NTT \gls{CIM}~\cite{takesue2025} is an opto-electronic physical optimizer for quadratic Ising Hamiltonians of the form
\begin{align} \label{eqn:cim_ising_energy}
	H_{\mathrm{Ising}}(\sigma) = - \sum_{1 \leq i<k \leq n} J_{i,k}\sigma_i\sigma_k
\end{align}
with spins $\sigma \in \{-1,+1\}^n$ and an Ising matrix $J \in \mathcal{R}^{n\times n}$ with an 8-bit coefficient range $\mathcal{R} := \{-127,-126,\ldots,0,\ldots,126,127\} \subset \mathbb{Z}$. The machine searches heuristically for low-energy spin configurations by exploiting the collective dynamics of time-multiplexed \glspl{DOPO}, which are circulating in a common fiber cavity. Each computational \gls{DOPO} pulse represents one Ising spin.

\begin{figure}[ht!]
	\centering
	\includegraphics[width=10cm]{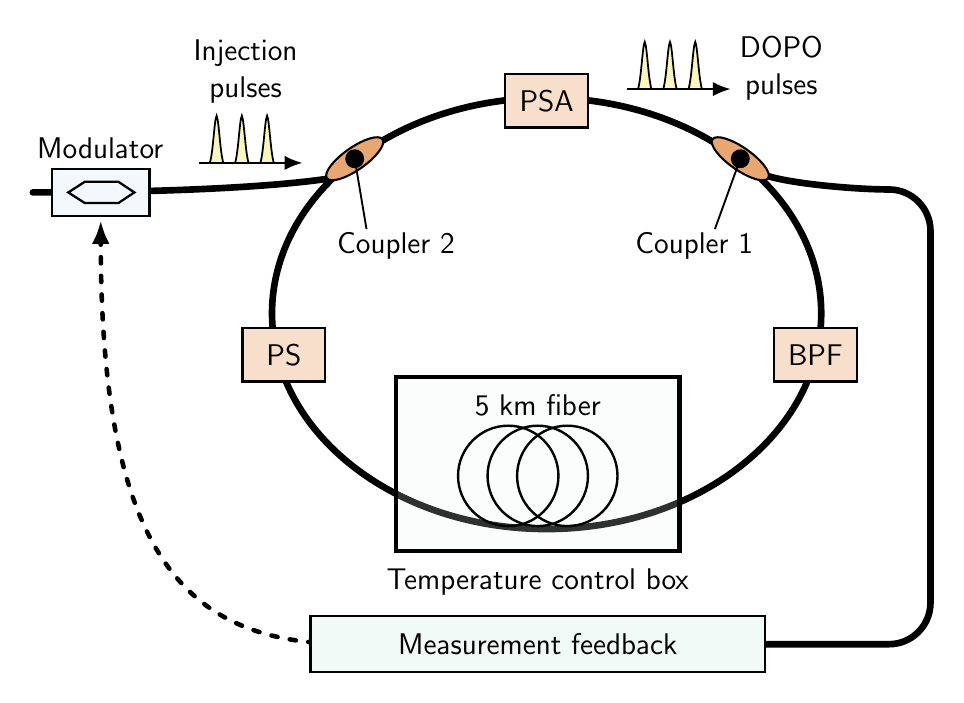}
	\caption{Hardware setup of the \gls{CIM} used in the experiments.}
	\label{fig:cim}
\end{figure}

The hardware layout is sketched in \cref{fig:cim}. The central optical element is a 5 km fiber loop placed in a temperature-controlled box to stabilize the time-multiplexed cavity signal. The circulating pulse train passes through a \gls{PSA}, which supplies parametric gain to the spin-carrying quadrature of the \gls{DOPO} pulses. A \gls{PS} controls the cavity round-trip phase, while a \gls{BPF} suppresses spectral components outside the desired signal band. Together, these components maintain stable oscillation of the pulse train and support the bistable phase dynamics needed for representing spins.

The pulses are generated at \SI{5.0}{\giga\hertz}, and the cavity round-trip time is approximately \SI{24.7}{\micro\second}. In total, the system contains \num{123572} \gls{DOPO} pulses. These are divided into a signal sequence of \num{100512} pulses and a monitor sequence of \num{23060} pulses. The monitor sequence is used to identify the start of the signal sequence in each round trip. Within the signal sequence, the \num{50256} odd-numbered pulses are used as computational pulses and the same number of even-numbered pulses are used for cavity stabilization. In the present experimental configuration, the number of available computational pulses is further reduced: \num{16} pulses are reserved as header pulses, \num{32} pulses are reserved for an independent hardware quality-check (monitor problem), and one additional pulse is kept unused as a separator. Consequently, at most $N_{\mathrm{CIM}}:=\num{50256}-\num{16}-\num{32}-1=\num{50207}$ pulses are available for the benchmark problems. Each computational \gls{DOPO} pulse represents a spin in one of two phase states, conventionally $0$ and $\pi$ relative to the pump phase. These phases are identified with $\sigma_i=+1$ and $\sigma_i=-1$, respectively. This means that we can solve Ising problems, \cref{eqn:cim_ising_energy}, with $n \leq N_{\mathrm{CIM}}$.

The Ising couplings are implemented through a measurement-feedback loop. A fraction of the circulating field is extracted (via coupler 1) and measured by homodyne detection, yielding the spin-carrying quadrature amplitudes of the computational pulses. The spin is read out from the sign of these amplitudes. These measurement signals are digitized and processed by an electrical feedback unit based on a \gls{FPGA} cluster. The \gls{FPGA} cluster evaluates the amplitude of the feedback for each spin; the computed feedback values are converted back to analog optical signals, modulated into injection pulses, and inserted into the corresponding time slots of the cavity (via coupler 2). In this way, the programmed Ising matrix enters the optical dynamics through repeated measurement, electronic computation, and coherent optical injection. Because the hardware relies on the finite numerical precision and coefficient range supported by the electronic feedback system, it can only process Ising problems with integer coefficients in the 8-bit range as defined by $\mathcal{R}$.

A phenomenological description of the coupled dynamics for the quadrature $X_i$ (of the $i$th \gls{DOPO} pulse) reads
\begin{align} \label{eqn:dopo_feedback}
	\frac{d X_i}{dt} = (\epsilon-\gamma)X_i - \beta X_i^3 + \eta \sum_k J_{i,k}X_k + \xi_i(t),
\end{align}
where $\epsilon$ denotes the parametric gain, $\gamma$ the effective linear loss, $\beta$ the nonlinear saturation, $\eta$ the feedback gain, and $\xi_i(t)$ the noise. In the uncoupled deterministic limit, below threshold $\epsilon<\gamma$, the stable solution is the zero-amplitude state, \ie, $X_i=0$. Above threshold, $\epsilon>\gamma$, this zero-amplitude state becomes unstable and two stable non-zero amplitudes emerge. Their signs correspond to the two Ising spin values. The feedback term biases the phase selection according to the programmed Ising couplings with effective feedback gain $\eta$. With the sign convention from \cref{eqn:cim_ising_energy}, positive couplings favor equal spin signs and negative couplings favor opposite spin signs. After the feedback evolution, the final phase pattern of the computational pulses is measured and interpreted as a candidate Ising spin configuration. For a more detailed treatment of \gls{CIM} dynamics, including numerical models of coupled \gls{DOPO} systems, we refer to Ref.~\cite{bohm2018}. In measurement-feedback Ising machines, the feedback operation is intrinsically time-discrete, which can modify the effective range of dynamical hyperparameters and their sensitivity compared with the continuous-time description~\cite{sevenants2026}.

\subsection{Optimization Models} \label{sec:modeling}

We map the \gls{PAS} problem to a form suitable for the \gls{CIM} in two stages. First, we introduce a basic \gls{QUBO} formulation that encodes job-to-machine assignments, machine-wise job sequences, the scalarized scheduling objective, and the feasibility constraints. We then derive a \gls{CIM}-oriented variant of this model by modifying the sequence encoding, reshaping selected objective and penalty terms, and transforming the resulting \gls{QUBO} into a purely quadratic Ising Hamiltonian. This solver-specific reformulation is designed to preserve the scheduling structure while ensuring compatibility with the technical requirements of the \gls{CIM}.

\subsubsection{QUBO}

In analogy to the \gls{QCBO} model from Ref.~\cite{awasthi2024}, we define a set of $T_m$ time slots $\mathcal{T}_m:=\{1,\dots,T_m\}$ to track job sequences on machine $m \in \mathcal{M}$. The time slots index positions in the machine sequence and do not represent discretized physical time intervals. Each job $j \in \mathcal{J}$ can then be assigned to a time slot $t \in \mathcal{T}_m$ on $m$. The most general encoding is obtained by defining the number of time slots on machine $m$ as the number of eligible jobs on that machine $J_m := |\{j \in \mathcal{J} \mid m \in \mathcal{E}_j\}|$, \ie, $T_m = J_m$. In practice, smaller choices $T_m \leq J_m$ can be advantageous because they reduce the model size while retaining sufficient scheduling flexibility.

The decision variables $x_{m,t,j} \in \{0,1\} \,\forall\,m \in \mathcal{M} \,\forall\,t \in \mathcal{T}_m \,\forall\,j \in \mathcal{J}$ are defined as
$x_{m,t,j} = 1$ if job $j$ is processed by machine $m$ in time slot $t$, and $x_{m,t,j} = 0$ otherwise. Machine eligibility is taken into account by setting infeasible assignments to zero, \ie, $x_{m,t,j}:=0 \,\forall\, j \in \mathcal{J} \,\forall\, t \in \mathcal{T}_m \,\forall\, m \in \mathcal{M} \setminus \mathcal{E}_j$. The total number of decision variables is consequently given by
\begin{align} \label{eqn:D:full}
	D_{\mathrm{full}} := D(J_m)
\end{align}
with $D := D(T_m) := \sum_{m \in \mathcal{M}} J_m T_m$. We denote the vector of decision variables by $x \in \{0,1\}^D$.

A feasible \gls{PAS} schedule requires that each job is assigned to exactly one machine and one time slot, that each time slot on each machine is only occupied once, and that the assigned jobs on each machine form a gap-free sequence starting at $t=1$. These constraints are enforced through three quadratic penalty terms. The first penalty
\begin{align} \label{eqn:P1}
	P_1(x) := \sum_{\substack{m \in \mathcal{M}\\ t \in \mathcal{T}_m}} \biggl( \sum_{j \in \mathcal{J}} x_{m,t,j} \biggr) \biggl( \sum_{j \in \mathcal{J}} x_{m,t,j}-1 \biggr)
\end{align}
prevents assigning more than one job to the same machine and time slot. The second penalty
\begin{align} \label{eqn:P2}
	P_2(x) := \sum_{\substack{m \in \mathcal{M}\\ t \in \mathcal{T}_m}} \biggl( 1-\sum_{j \in \mathcal{J}}x_{m,t,j} \biggr) \biggl( \sum_{j \in \mathcal{J}}x_{m,t+1,j} \biggr),
\end{align}
in combination with $P_1(x)$, enforces gap-free sequences on each machine, where terms with indices outside the defined time-slot range are omitted. Finally, the third penalty
\begin{align} \label{eqn:P3}
	P_3(x) := \sum_{j \in \mathcal{J}}
	\biggl( \sum_{\substack{m \in \mathcal{M}\\ t \in \mathcal{T}_m}} x_{m,t,j}-1 \biggr)^2
\end{align}
ensures that every job is processed exactly once.

The \gls{PAS} objective consists of three terms. First, load balancing is modeled by the sum of squared processing loads,
\begin{align} \label{eqn:O1}
	O_1(x) :=
	\sum_{m \in \mathcal{M}}
	\biggl( \sum_{\substack{j \in \mathcal{J}\\ t \in \mathcal{T}_m}} p_j \cdot x_{m,t,j} \biggr)^2.
\end{align}
Second, the process value is maximized by minimizing its negative contribution,
\begin{align} \label{eqn:O2}
	O_2(x) := -\sum_{\substack{j \in \mathcal{J}\\m \in \mathcal{M}\\t \in \mathcal{T}_m}} v_{j,m} \cdot x_{m,t,j}.
\end{align}
Third, sequence-dependent setup times are represented by
\begin{align} \label{eqn:O3}
	O_3(x) := \sum_{\substack{i,j \in \mathcal{J}\\ i \neq j\\ m \in \mathcal{M}\\ t \in \mathcal{T}_m}} s_{i,j}\cdot x_{m,t,i}\cdot x_{m,t+1,j},
\end{align}
where again terms with indices outside the defined time-slot range are omitted.

The resulting \gls{QUBO} reads
\begin{align} \label{eqn:QUBO}
	\min_{x \in \{0,1\}^D} O_{\mathrm{QUBO}}(x)
\end{align}
with the objective
\begin{align} \label{eqn:QUBO_objective}
	O_{\mathrm{QUBO}}(x) := O_{\mathrm{PAS}}(x) + \sum_{i=1}^3 \lambda_i P_i(x),
\end{align}
which comprises the \gls{PAS} objective
\begin{align} \label{eqn:PAS_objective}
	O_{\mathrm{PAS}}(x) := \sum_{i=1}^3 O_i(x)
\end{align}
and a sum of penalty terms with penalty weights $\lambda_i \geq 0$. The \gls{PAS} objective represents the application-level quality of a feasible production schedule. Smaller values correspond to better schedules. By definition, only schedules with vanishing penalty terms are feasible.

\subsubsection{CIM-oriented Ising Model} \label{sec:cim-oriented ising model}

The \gls{CIM} natively optimizes quadratic Ising Hamiltonians as defined in \cref{eqn:cim_ising_energy}. We therefore transform the \gls{QUBO}, \cref{eqn:QUBO}, into a hardware-compliant Ising formulation. Beyond satisfying the hardware requirements, we use the reformulation to tailor the problem representation to the characteristics of the \gls{CIM}. The transformation has five purposes: (i) increasing the symmetry of the schedule representation, (ii) reducing unfavorable coefficient ranges in the energy landscape, (iii) bit-to-spin conversion, (iv) removing linear Ising terms, and (v) ensuring an 8-bit coefficient range. In the following, we describe this five-step process.

In the first step, the time-slot encoding is modified. In the \gls{QUBO}, each machine sequence is required to start at $t=1$. For the \gls{CIM} formulation, we instead use a cyclic time-slot representation. A job sequence on machine $m$ may start at any time slot, but the occupied slots must form one contiguous block on the cyclic time axis. The cyclic representation is intended to retain at least one unoccupied slot on each used machine. This empty slot acts as a separator that breaks the cyclic representation into a linear production sequence. This approach introduces multiple equivalent encodings of the same physical schedule and avoids privileging a particular start position in the Ising energy. The first two penalties, \cref{eqn:P1,eqn:P2}, need to be reformulated accordingly, which leads to
\begin{align} \label{eqn:P1prime}
	P_1'(x) := \sum_{\substack{m \in \mathcal{M}\\ t \in \mathcal{T}_m}} \biggl( 2 \sum_{j \in \mathcal{J}} x_{m,t,j} - 1 \biggr)^2,
\end{align}
and
\begin{align} \label{eqn:P2prime}
	P_2'(x) := \sum_{\substack{i,j \in \mathcal{J}\\ m \in \mathcal{M}\\ t \in \mathcal{T}_m}} \left( x_{m,t,i}\cdot x_{m,t,j} - x_{m,t,i}\cdot x_{m,t^+,j} \right),
\end{align}
respectively, where $t^+:= (t\bmod T_m)+1$ denotes the cyclic successor of $t$ on machine $m$. The third penalty, \cref{eqn:P3}, remains unchanged; we define $P'_3(x):=P_3(x)$ for a consistent notation.

To make the interpretation of $P'_1(x)$ and $P'_2(x)$ explicit, we define the occupation number of time slot $t$ on machine $m$ as $n_{m,t}:=\sum_{j\in\mathcal{J}}x_{m,t,j}$. Under the single-occupancy condition favored by $P'_1(x)=\sum_{m,t}(2n_{m,t}-1)^2=4P_1(x)+\sum_m T_m$, we have $n_{m,t}\in\{0,1\}$. Then, \cref{eqn:P2prime} can equivalently be written as
\begin{align} \label{eqn:P2prime_blocks}
    P'_2(x) = \sum_{\substack{m\in\mathcal{M}\\t\in\mathcal{T}_m}} \left( n_{m,t}^2-n_{m,t} \cdot n_{m,t^+} \right) = \frac{1}{2} \sum_{\substack{m\in\mathcal{M}\\t\in\mathcal{T}_m}} \left( n_{m,t}-n_{m,t^+} \right)^2.
\end{align}
Therefore, each change between an occupied and an unoccupied time slot contributes one to the squared difference in
\cref{eqn:P2prime_blocks}. Since every non-empty and non-full occupied block on the cyclic time axis has one occupied-to-empty and one empty-to-occupied boundary, the factor $1/2$ implies that $P'_2(x)$ counts the number of contiguous occupied blocks. Thus, a machine containing one contiguous non-empty sequence and at least one unoccupied slot contributes one, whereas a fragmented sequence contributes more than one. An empty or fully occupied machine instead contributes zero, since its occupation number is constant along the complete cyclic time axis. The intended encoding therefore assumes that each used machine retains at least one unoccupied slot, which acts as a separator of the cyclic sequence. Furthermore, a secondary bias is associated with $P'_2(x)$: if each used machine contains exactly one non-empty, non-full contiguous block, then $P'_2(x)=M_{\mathrm{used}}$, where $M_{\mathrm{used}} \in \{1,\dots,M\}$ denotes the number of used machines. Consequently, $P'_2(x)$ not only penalizes fragmentation but, for a variable number of used machines, also favors schedules using fewer machines. This effect has to be balanced against the load-balancing objective and the remaining terms of the CIM-oriented objective.

In the second step, we replace the objective terms, \cref{eqn:O1,eqn:O2,eqn:O3}, by shifted versions with a smaller dynamic range around the expected optimum. The shifted objectives preserve the ranking of schedules on the intended feasible subspace under the stated assumptions; outside this subspace they deliberately reshape the energy landscape.

For load balancing, we use
\begin{align} \label{eqn:O1prime}
	O_1'(x) := \sum_{m \in \mathcal{M}} \biggl( \sum_{\substack{j \in \mathcal{J}\\ t \in \mathcal{T}_m}} p_j\cdot  x_{m,t,j} - p_{\mathrm{target}} \biggr)^2,
\end{align}
where $p_{\mathrm{target}} \in \mathbb{Z}$ is an estimate of the desired processing load per machine. Similarly, we use
\begin{align} \label{eqn:O2prime}
	O_2'(x) := \sum_{\substack{j \in \mathcal{J}\\m \in \mathcal{M}\\t \in \mathcal{T}_m}} \left( v_{\mathrm{target}} - v_{j,m} \right)\cdot  x_{m,t,j}
\end{align}
for the process-value term with expected center $v_{\mathrm{target}} \in \mathbb{Z}$. The setup-time term is adapted to the cyclic time-slot representation and centered around  $s_{\mathrm{target}} \in \mathbb{Z}$, \ie,
\begin{align} \label{eqn:O3prime}
	O_3'(x) := \sum_{\substack{i,j \in \mathcal{J}\\ i \neq j\\ m \in \mathcal{M}\\ t \in \mathcal{T}_m}} \left( s_{i,j}-s_{\mathrm{target}} \right) \cdot x_{m,t,i} \cdot x_{m,t^+,j}.
\end{align}

On the subspace satisfying the constraint $P_3(x)=0$, we have $O'_1(x)=O_1(x)-2p_{\mathrm{target}}\sum_jp_j+Mp_{\mathrm{target}}^2$ and $O'_2(x)=O_2(x)+J v_{\mathrm{target}}$, respectively. Hence, both transformed objectives differ from their original counterparts only by constants. If we additionally assume single slot occupancy and that the occupied slots of every used machine form one non-empty, non-full contiguous cyclic block of jobs, we can cut each cyclic sequence at an unoccupied slot and rotate it into a corresponding linear encoding such that $O'_3(x)=O_3(x)-s_{\mathrm{target}}(J-M_{\mathrm{used}})$, which is a preference for schedules using fewer machines.

For the problem instances considered in this paper, the load balancing is an integral part of the objective, which becomes dominant for sufficiently imbalanced distributions of jobs to machines. We consequently expect high-quality schedules to use all machines, \ie, $M_{\mathrm{used}}=M$. Under this additional assumption, $O'_3(x)$ and $O_3(x)$ differ only by a constant. Furthermore, $P'_2(x)$ becomes a constant.

The resulting CIM-oriented \gls{QUBO} reads
\begin{align} \label{eqn:QUBO:CIM}
	\min_{x \in \{0,1\}^D} O_{\mathrm{CIM}}(x)
\end{align}
with the effective objective
\begin{align} \label{eqn:CIM_objective}
	O_{\mathrm{CIM}}(x) := R \sum_{i=1}^3 O_i'(x) + \sum_{i=1}^3 \lambda_i P_i'(x) = \sum_{i=1}^6 f_i E_i(x),
\end{align}
where we introduce the scaling factor $R>0$. Furthermore, we define the components
\begin{align} \label{eqn:CIM_objective:E}
	E(x) := c ( O'_1(x), O'_2(x), O'_3(x), P'_1(x), P'_2(x), P'_3(x) )
\end{align}
and factors
\begin{align} \label{eqn:CIM_objective:f}
	f := \frac{1}{c} ( R, R, R, \lambda_1, \lambda_2, \lambda_3 ).
\end{align}
The global factor $c\in 8\mathbb{N}$ ensures the emergence of an integer precursor Hamiltonian for each component with even field strengths, which is a prerequisite for our field term removal strategy. The corresponding derivation is provided in \extref{app:auxiliary spins}. We use the smallest positive choice $c:=\num{8}$ throughout our evaluations. The scaling of the original \gls{QUBO} components is later compensated by the multiplication with $f$.

In the third step, the binary variables are transformed to Ising spins $\sigma_k \in \{-1,+1\}$ via
\begin{align} \label{eqn:qubo_to_ising}
	x_k = \frac{\sigma_k+1}{2},
\end{align}
where we use a single index $k \in \{1,\dots,D\}$ to simplify the notation. We perform the variable replacement $E_i(x) \rightarrow E_i'(\sigma)$, \cref{eqn:qubo_to_ising}, for each component $i \in \{1,\dots,6\}$ and arrive at the expression
\begin{align} \label{eqn:component_with_field}
	E'_i(\sigma) = \sum_{k,l=1}^{D} J^{(i)}_{k,l}\sigma_k\sigma_l + \sum_{k=1}^{D} h^{(i)}_k\sigma_k
\end{align}
with Ising matrix $J^{(i)} \in \mathbb{Z}^{D \times D}$ and field $h^{(i)} \in 2\mathbb{Z}^D$; the constant term is omitted.

The fourth step considers linear terms in the objective function. We restrict the experiments in this work to field-free Ising problems comprising only pairwise interactions. The linear field term is eliminated by introducing auxiliary spins. Closely following the approach from Ref.~\cite{takesue2025}, we use $N_{\mathrm{aux}}$ auxiliary spins $\sigma_a' \in \{-1,+1\}$ with $a \in \{1,\dots,N_{\mathrm{aux}}\}$ to represent the field contribution by additional quadratic couplings via
\begin{align} \label{eqn:auxiliary_spins}
	\sum_{k=1}^{D} h^{(i)}_k \sigma_k \longrightarrow \sum_{k=1}^{D} \sum_{a=1}^{N_{\mathrm{aux}}} H^{(i)}_{k,a}\sigma_k\sigma'_a -\sum_{a,b=1}^{N_{\mathrm{aux}}} F^{(i)}_{a,b}\sigma'_a\sigma'_b
\end{align}
for each component $i \in \{1,\dots,6\}$, where the field-to-auxiliary couplings satisfy 
\begin{align} \label{eqn:hk}
    h^{(i)}_k=\sum_{a=1}^{N_{\mathrm{aux}}} H^{(i)}_{k,a} \,\forall\, k \in \{1,\dots,D\}.
\end{align}
The ferromagnetic couplings $F^{(i)}_{a,b}\geq 0 \,\forall\, a,b \in \{1,\dots,N_{\mathrm{aux}}\}$ favor alignment of the auxiliary spins, so that the original linear fields are recovered up to a global spin flip. The resulting Ising problem $\min_{\tilde{\sigma} \in \{-1,+1\}^{D'}} \tilde{H}(\tilde{\sigma})$ is based on the quadratic Ising Hamiltonian
\begin{align} \label{eqn:Ising:H}
	\tilde{H}(\tilde{\sigma}) & = \sum_{i=1}^{6} f_i \left[ \sum_{k,l=1}^{D} J^{(i)}_{k,l}\sigma_k\sigma_l + \sum_{k=1}^{D} \sum_{a=1}^{N_{\mathrm{aux}}} H^{(i)}_{k,a}\sigma_k\sigma'_a -\sum_{a,b=1}^{N_{\mathrm{aux}}} F^{(i)}_{a,b}\sigma'_a\sigma'_b \right] = \sum_{k,l=1}^{D'} \tilde{J}_{k,l}\tilde{\sigma}_k\tilde{\sigma}_l,
\end{align}
where $\tilde{\sigma} := (\sigma,\sigma')$ contains both original and auxiliary spins, which are $D':=D+N_{\mathrm{aux}}$ spins in total. The effective Ising matrix $\tilde{J} \in \mathbb{R}^{D' \times D'}$ results from the summation of all components. 

The auxiliary spin encoding is described in more detail in \extref{app:auxiliary spins}. The transformation is exact only for fully aligned auxiliary spins. For partially aligned auxiliary spins, we use a majority vote as a practical heuristic to decide a common orientation. However, in this case, the field-free energy is not exactly equivalent to that of the original Ising model.

Finally, in the fifth step, we reduce the Ising Hamiltonian $\tilde{H}(\tilde{\sigma})$ to the eligible form, \cref{eqn:cim_ising_energy}, which contains an upper triangle Ising matrix with 8-bit integer coefficients. For this purpose, we define an effective Ising matrix $\hat{J} \in \mathcal{R}^{D' \times D'}$ as 
\begin{align} \label{eqn:J:round}
	\hat{J}_{i,j} := \begin{cases} - \left\lfloor \frac{\alpha \cdot (\tilde{J}_{i,j}+\tilde{J}_{j,i})}{\max_{1\leq k<l\leq D'}|\tilde{J}_{k,l}+\tilde{J}_{l,k}|} \right\rceil & \text{if } i < j, \\ 0 & \text{if } i \geq j. \end{cases}
\end{align}
Here, $\lfloor\cdot\rceil$ denotes a rounding to the nearest integer and $\alpha \in (0,127]$ is a rounding factor. This transformation $\tilde{H}(\tilde{\sigma}) \rightarrow \hat{H}(\tilde{\sigma})$ is the final step of the model transformation. The resulting Ising Hamiltonian reads \begin{align} \label{eqn:CIM:H}
    \hat{H}(\tilde{\sigma}) := - \sum_{1 \leq i < j \leq D'} \hat{J}_{i,j} \tilde{\sigma}_i\tilde{\sigma}_j
\end{align}
and is eligible for the \gls{CIM}.

The rounding procedure introduces a quantization error in the Ising representation for the \gls{CIM}~\cite{sevenants2025,muecke2023,ohno2026}. Although large-value instances could in principle be more sensitive to quantization, we do not observe an obvious degradation of their application-level results in our experiments. However, a more comprehensive analysis of the isolated effects of coefficient quantization is beyond the scope of this work.

In summary, the \gls{CIM}-oriented model is not an exact reformulation. Before the final coefficient quantization, the model still preserves the ranking of feasible solutions under the assumptions stated above, whereas the infeasible energy landscape is deliberately reshaped. The final rounding step introduces an additional approximation for the entire energy landscape.

\subsection{Solver Workflows} \label{sec:solvers}

In the following section, we describe how the \gls{CIM} and the baseline solvers are used in the benchmark. Specific solver parameters and implementation details are reported in \extref{app:configuration}.

\subsubsection{CIM Hardware} \label{sec:solvers:cim hardware}

As discussed above, the load-balancing contribution to the objective favors schedules that distribute the jobs across all available machines. We therefore expect the number of jobs assigned to an individual machine in high-quality schedules to be of the order of the average number of jobs per machine, $J/M$. This expectation is supported by an analytical evaluation of the expected \gls{PAS} objective under the randomized instance-generation model, as shown in \extref{app:expected qubo energy}. Based on this observation, we limit the number of time slots per machine to
\begin{align} \label{eqn:Tm}
    T_m = T_m(l) := \left\lfloor \frac{J}{M}\cdot l \right\rfloor,
\end{align}
where the cutoff parameter $l \geq 1$ allows individual machines to accommodate more jobs than the average. We choose $l:=\num{1.5}$ for all instances considered here, which results in
\begin{align} \label{eqn:D:CIM}
	D_{\mathrm{CIM}} := D(T_m(l=\num{1.5}))
\end{align}
decision variables for the \gls{CIM}-oriented \gls{QUBO} \cref{eqn:QUBO:CIM}. The effective number of spins $D_{\mathrm{CIM}}':=D_{\mathrm{CIM}}+N_{\mathrm{aux}}$ for the finalized Ising problem, \cref{eqn:CIM:H}, also comprises the auxiliary spins. It varies across the different instances.

If $D_{\mathrm{CIM}}'$ is smaller than $N_{\mathrm{CIM}}$ for an instance, the same instance is embedded as $n_{\mathrm{copy}} := \lfloor N_{\mathrm{CIM}} / D'_{\mathrm{CIM}} \rfloor$ uncoupled block-diagonal copies on the device. This increases the number of results obtained per hardware run. Each hardware run consists of repeating the execution $n_{\mathrm{sample}} := 32$ times, leading to $n_{\mathrm{total}} := n_{\mathrm{copy}} n_{\mathrm{sample}}$ solution candidates. A majority vote of the auxiliary spins selects the global gauge sign of the Ising Hamiltonian for each solution candidate. However, not all $n_{\mathrm{total}}$ results are further evaluated. For each sample, a quality filter is applied and all samples that do not satisfy the quality threshold are discarded (which means that all $n_{\mathrm{copy}}$ solution candidates within this sample are discarded). The quality filter is realized through \num{32} reserved computational pulses that solve an independent MaxCut monitor problem with known optimal objective for each sample. The sample is accepted if the measured objective of the monitor problem does not fall below a prescribed threshold. Samples that are not accepted because of the monitor problem are not further considered.

The $n_{\mathrm{copy}}$ solution candidates within each of the remaining samples are further evaluated. Specifically, each solution candidate is postprocessed using a lightweight classical repair algorithm to transform potentially infeasible solutions into feasible schedules. The repair heuristic is designed to be fast and easy to interpret, preserves the information contained in the solver output and repairs only job assignments that are missing, ambiguous or infeasible. It first determines a unique machine assignment for every job from the support contained in the raw time-slot variables; if this support is ambiguous or absent, eligible machines are selected using their marginal load-and-value contribution to the objective. In a second step, jobs assigned to each machine are grouped according to their supported time slots and traversed in cyclic order to reconstruct the machine sequence. Jobs with ambiguous or missing slot information are deferred and inserted using a deterministic greedy ordering based on sequence-dependent setup times. The procedure therefore guarantees that every job is assigned to exactly one eligible machine and appears exactly once in the reconstructed schedule, while modifying the raw candidate only where an unambiguous feasible interpretation is not available. A detailed description of the repair heuristic can be found in \extref{app:repair heuristic}.

If multiple solution candidates are available within the same run, the repair procedure is applied independently to each. The final reported solution is the repaired schedule with the smallest objective value among all candidates. Hence, for each instance run, the single postprocessed result with the best application-level objective is chosen as the outcome. 

The total runtime of the \gls{CIM} workflow
\begin{align} \label{eqn:cim_total_time}
	t_{\mathrm{CIM}} := t_{\mathrm{device}} + t_{\mathrm{overhead}} + t_{\mathrm{post}}
\end{align}
consists of three contributions:
\begin{itemize}
    \item  The device runtime $t_{\mathrm{device}}$, which is constant across the experiments. Each sample is generated over $n_{\mathrm{circ}}:=\num{780}$ cavity round trips. With the cavity round-trip time $t_{\mathrm{rt}}:=\SI{24.7}{\micro\second}$, the device runtime for $n_{\mathrm{sample}}$ samples is $ t_{\mathrm{device}} := t_{\mathrm{rt}} n_{\mathrm{circ}} n_{\mathrm{sample}} = \SI{616.512}{\milli\second}$.
    \item The device-configuration overhead $t_{\mathrm{overhead}}$, which mainly arises from loading the instance data onto the \gls{FPGA}. This contribution was not explicitly measured during the experiments. We therefore use a conservative value of $t_{\mathrm{overhead}}:=\SI{3}{\second}$, which exceeds the configuration times observed in all preliminary tests.
    \item The postprocessing time $t_{\mathrm{post}}$, which includes processing the measured spin samples and applying the repair heuristic. It can vary between runs. The postprocessing implementation used in these experiments was not optimized for runtime; consequently, $t_{\mathrm{post}}$ may be reduced through a more efficient implementation.
\end{itemize}
The time required to construct the Ising model is not included in $t_{\mathrm{CIM}}$. The \gls{CIM} was configured and calibrated on site in Japan and operated remotely from Germany; communication delays and other overheads associated with remote operation are likewise excluded.

\subsubsection{Baselines}

As baselines, we use a \gls{CIM} simulator, \gls{ABS}, and Gurobi. Each baseline is applied to the model formulation most suitable for the respective solver. For each solver, we keep track of the resulting objective and the solver-workflow runtime, which is the end-to-end wall-clock runtime excluding model construction.

The \gls{CIM} simulator is evaluated on the same Ising model as the physical hardware, \cref{eqn:CIM:H}. One run consists of \num{1000} independent simulator executions. The same repair heuristic as for the physical \gls{CIM} is applied independently to every returned spin configuration, and the repaired schedule with the smallest application-level objective is selected as the run outcome. In contrast to the hardware runs, no solution filtering based on a monitor problem is applied.

We use \gls{ABS} to solve the \gls{QUBO} formulation, \cref{eqn:QUBO}. A run consists of a single solver execution, returning one incumbent solution. No postprocessing is applied. The reported runtime is the time at which the returned incumbent solution was first found. The solver may continue to run until the configured time limit without further improvement.

Finally, Gurobi is used to solve the \gls{MICP} formulation from Ref.~\cite{awasthi2024}. One run consists of executing Gurobi until either an optimal solution is found or the prescribed time limit of $T_{\mathrm{max}}:=\SI{3}{\hour}=\SI{10800}{\second}$ is reached. If the time limit is reached, the incumbent solution found up to that point is returned. No postprocessing is applied.

\subsection{Benchmark Protocol} \label{sec:benchmark protocol}

For our benchmarks, we used the solvers described in \cref{sec:solvers} to solve the \gls{PAS} instances introduced in \cref{sec:pas}. For each solver–instance pair, we performed either a single run or multiple independent runs. The number of runs was chosen based on the expected variability of each solver: we usually performed five runs for the \gls{CIM} hardware, three to five runs for the \gls{CIM} simulator, one run for Gurobi, and up to one run for \gls{ABS}; a detailed report of run attempts is provided in \extref{app:runs}. All runs that returned a feasible solution are considered in our analysis.

Our benchmark considers the resulting application-level objectives, \cref{eqn:PAS_objective}, and solver-workflow runtimes. For the \gls{CIM} hardware and the \gls{CIM} simulator, the reported workflow runtime is the wall-clock time from solver execution to the postprocessed solution candidate, excluding model construction. For \gls{ABS}, we report the wall-clock time at which the final returned incumbent was first found, excluding model construction. Gurobi workflow times are defined according to the respective incumbent-based comparisons below, excluding model construction. 

In this study, we focus on a comparison of the physical \gls{CIM} with Gurobi. For each instance, each feasible physical \gls{CIM} run is compared separately with the time-stamped history of incumbent solutions obtained from the single Gurobi run for that instance (incumbent trajectory). Thus, when multiple \gls{CIM} runs are available for one instance, the same Gurobi run is reused as the reference for all corresponding comparisons.

As a relative performance measure, we define the \emph{relative objective gap}
\begin{align} \label{eqn:obj_gap}
    G := \frac{O_{\mathrm{PAS}}^{\mathrm{Gurobi}}-O_{\mathrm{PAS}}^{\mathrm{CIM}}}{O_{\mathrm{PAS}}^{\mathrm{Gurobi}}}
\end{align}
between the solution $O_{\mathrm{PAS}}^{\mathrm{CIM}}$ from the \gls{CIM} hardware workflow and the incumbent solution $O_{\mathrm{PAS}}^{\mathrm{Gurobi}}$ found by Gurobi up to the total \gls{CIM} workflow runtime $t_{\mathrm{CIM}}$, \cref{eqn:cim_total_time}. Thus, each feasible \gls{CIM} run contributes one run-level comparison whenever a feasible Gurobi incumbent is available at the corresponding \gls{CIM} runtime. By definition, results from Gurobi and the \gls{CIM} workflow are feasible and of the application-level form of $O_{\mathrm{PAS}}$, \cref{eqn:PAS_objective}. For all solutions considered within this work, $O_{\mathrm{PAS}}^{\mathrm{Gurobi}} > 0$ and $O_{\mathrm{PAS}}^{\mathrm{CIM}} > 0$. Hence, the gap $G$ becomes positive if the \gls{CIM} objective is superior and negative if the Gurobi objective is superior.

Furthermore, to quantify the relative runtime of a \gls{CIM} run and a Gurobi run, we define the \emph{time-to-target ratio}
\begin{align} \label{eqn:Rt}
    R_t := \frac{t_{\mathrm{Gurobi}\rightarrow\mathrm{CIM}}}{t_{\mathrm{CIM}}},
\end{align}
where $t_{\mathrm{Gurobi}\rightarrow\mathrm{CIM}}$ is the time required by Gurobi to first reach an incumbent solution at least as good as the achieved \gls{CIM} objective and $t_{\mathrm{CIM}}$ is the \gls{CIM} solver-workflow runtime, \cref{eqn:cim_total_time}. For $R_t>1$, the \gls{CIM} reaches the corresponding objective faster than Gurobi, whereas for $R_t<1$, Gurobi reaches the objective faster than the \gls{CIM}. By definition, each $R_t$ value corresponds to an individual \gls{CIM} run, with the same instance-level Gurobi incumbent history reused for multiple \gls{CIM} runs when applicable.

The intermediate incumbent times used for the time-to-target analysis of Gurobi are recorded with a temporal resolution of \SI{1}{\second}, whereas the final Gurobi solver runtime is available at higher precision. Consequently, an intermediate incumbent time recorded as \SI{0}{\second} indicates an unresolved sub-second time-to-target.

\subsection{Statistical Analyses} \label{sec:statistics}

Unless stated otherwise, summary statistics are reported as the arithmetic mean and one standard deviation. Comparisons of the best objective values between the physical \gls{CIM} and the \gls{CIM} simulator or \gls{ABS} are performed at the instance level, such that each overlapping instance contributes one comparison. For the relative objective gap $G$, \cref{eqn:obj_gap}, and the time-to-target ratio $R_t$, \cref{eqn:Rt}, each feasible physical \gls{CIM} run constitutes one (independent) run-level observation. When multiple physical \gls{CIM} runs are available for the same instance, they are compared with the same instance-level Gurobi incumbent history.

The relative objective gap $G$ is evaluated only when Gurobi has produced a feasible incumbent by the corresponding \gls{CIM} workflow runtime $t_{\mathrm{CIM}}$, \cref{eqn:cim_total_time}. For the time-to-target analysis, runs for which Gurobi does not reach the corresponding \gls{CIM} target objective within $T_{\mathrm{max}}$ are treated as right-censored, since only the lower bound $t_{\mathrm{Gurobi}\rightarrow\mathrm{CIM}}>T_{\mathrm{max}}$ is known. Conversely, time-to-target observations recorded as \SI{0}{\second} due to the \SI{1}{\second} temporal resolution of the Gurobi incumbent updates are treated as left-censored, since only the upper bound $t_{\mathrm{Gurobi}\rightarrow\mathrm{CIM}}<\SI{1}{\second}$ is known. The corresponding bounds are not included in regression fits.

\section{Results} \label{sec:benchmark results}

We evaluate the solvers in terms of solution quality and runtime across the considered \gls{PAS} instances. We first summarize the run outcomes and identify the feasible results retained for the subsequent analyses. We then compare the \gls{CIM} hardware with Gurobi under a matched time budget and objective goal, including a broader comparison with the simulated \gls{CIM} and \gls{ABS}. Finally, we examine the results obtained with the full Gurobi time limit, and the influence of the repair heuristic.

\subsection{Run Outcomes}

\Cref{tab:solver-run-summary} summarizes the outcomes of all solver runs. Run outcomes are classified as attempted, completed, or feasible. An attempted run may fail for technical reasons, such as numerical instabilities of the \gls{CIM} simulator or hardware-related failures of the physical \gls{CIM}, in which case no processable result is returned. Overall, \num{855} of \num{934} run attempts on the physical \gls{CIM} (91.5\%) completed successfully. A completed run can either lead to a feasible \gls{PAS} schedule with an application-level objective or an infeasible \gls{PAS} schedule. For the \gls{CIM} hardware and simulator, feasibility is assessed at the end of the workflow, after the repair step. Consequently, any completed workflow run for which a candidate can be repaired yields a feasible \gls{PAS} schedule by construction. Unless stated otherwise, all feasible runs are considered for the subsequent analyses. A detailed report of all run attempts is provided in \extref{app:runs}.

\begin{table}[ht!]
\centering
\small
\caption{Summary of run outcomes. Completed runs comprise feasible and infeasible results, while attempted runs additionally comprise technical failures that returned no processable result. The final column lists the number of instances for which no feasible solution is available, either because every run failed or because no run was recorded.} \label{tab:solver-run-summary}
\begin{tabular}{lcccp{0.3\linewidth}}
\toprule
Solver
& \makecell{Feasible\\runs}
& \makecell{Completed\\runs}
& \makecell{Attempted\\runs}
& \makecell[l]{Instances without\\a feasible run} \\
\midrule
\gls{CIM} & 855 & 855 & 934 & 2 \\
\gls{CIM} simulator & 494 & 494 & 811 & 89 \\
\gls{ABS} & 28 & 36 & 36 & 161 \\
Gurobi & 188 & 188 & 189 & 1 \\
\bottomrule
\end{tabular}
\end{table}

For every instance on which the physical \gls{CIM} workflow was attempted, at least two feasible runs were achieved. For two instances, the required number of spins exceeds the available hardware capacity and therefore no physical \gls{CIM} runs were attempted for these instances. 

For the small-value instances, numerical failures of the \gls{CIM} simulator become apparent from approximately instance index \num{96} ($D_{\mathrm{CIM}}\approx\num{21000}$) onward. Apart from instance \num{100}, the simulator fails to return solutions for all instances from index \num{96} to \num{143}. For the large-value instances, the simulator returns solutions only for indices \num{145} to \num{147} and fails for index \num{144} and all instances from index \num{148} ($D_{\mathrm{CIM}}\approx\num{25000}$) onward. These failures result from numerical instabilities in the implementation used here, which cause the simulated state to develop non-finite numerical values and are therefore counted as failed runs. This limitation is specific to the chosen numerical solver and implementation and may be mitigated by alternative numerical schemes. We do not investigate this aspect further in the present work.

\subsection{Relative Objective}

\begin{figure}[ht!]
	\centering
    \begin{subfigure}{1.\textwidth}
    \centering
	\includegraphics[]{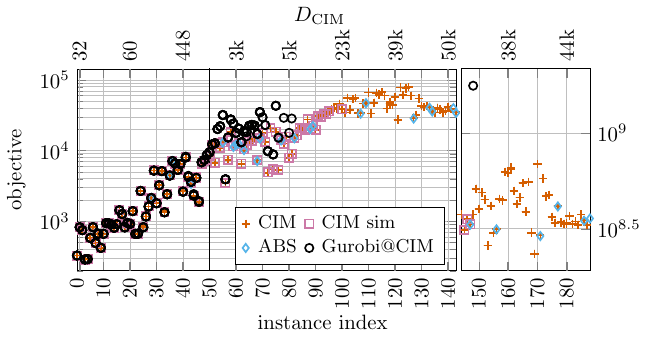}
    \caption{Application-level objective $O_{\mathrm{PAS}}$, \cref{eqn:PAS_objective}; smaller is better. For Gurobi, we show the incumbent objective reached within the corresponding physical \gls{CIM} workflow runtime, \cref{eqn:cim_total_time}. All shown solutions are feasible.}
    \label{fig:solution_comparison_obj:all}
    \end{subfigure}
    \begin{subfigure}{1.\textwidth}
    \centering
	\includegraphics[]{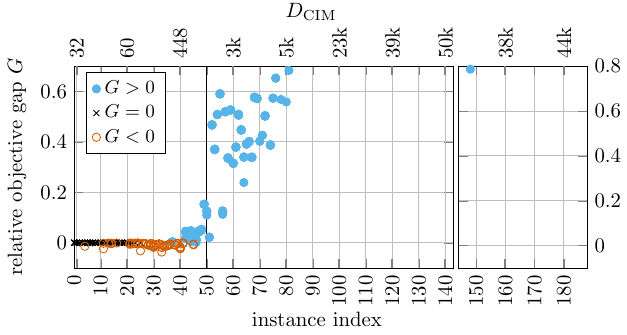}
    \caption{Relative objective gap $G$, \cref{eqn:obj_gap}, between the physical \gls{CIM} and Gurobi at the corresponding \gls{CIM} workflow runtime. Positive values indicate a lower objective for the \gls{CIM}.}
    \label{fig:solution_comparison_obj:g}
    \end{subfigure}
    \caption{Objective comparison for small-value (left) and large-value (right) instances. Bottom and top axes show the instance index and approximate number of \gls{CIM} decision variables $D_{\mathrm{CIM}}$, \cref{eqn:D:CIM}, respectively. The vertical line marks the crossover at instance index \num{50}. For the large-value domain, only one run-level comparison has a feasible Gurobi incumbent at the corresponding CIM workflow time and therefore contributes to panel (b).}
    \label{fig:solution_comparison_obj}
\end{figure}

\Cref{fig:solution_comparison_obj:all} reports the resulting application-level objectives $O_{\mathrm{PAS}}$, \cref{eqn:PAS_objective}. For the physical \gls{CIM} and the \gls{CIM} simulator, we consider the solution at the end of the respective workflows independent of the runtime. For each physical \gls{CIM} run, we consider the Gurobi incumbent found up to the corresponding \gls{CIM} workflow runtime, \cref{eqn:cim_total_time}, within the single Gurobi run. If Gurobi cannot find a feasible solution within the prescribed runtime, the respective run is omitted from the plot. For \gls{ABS}, we consider the incumbent solution within the total \gls{ABS} runtime. 

We find that the \gls{CIM} hardware, the \gls{CIM} simulator, and \gls{ABS} exhibit comparable application-level solution quality. The closest agreement is observed between the physical \gls{CIM} and the \gls{CIM} simulator. Among the \num{100} overlapping instances for which feasible results are available from both workflows, the best hardware objective is lower for \num{66} instances (66.0\%), equal for \num{26} (26.0\%), and higher for \num{8} (8.0\%). The corresponding relative objective difference, normalized by the best physical \gls{CIM} objective, is $\num{0.003}\pm\num{0.003}$, where positive values favor the hardware.

A different pattern is observed for \gls{ABS}. For all \num{26} overlapping instances for which feasible results are available from both \gls{ABS} and the physical \gls{CIM}, the reported \gls{ABS} objective is lower than the best objective obtained across all feasible physical \gls{CIM} runs for the corresponding instance. The improvement relative to the best physical \gls{CIM} objective is $\num{0.011}\pm\num{0.005}$.

Across all \num{329} feasible \gls{CIM} hardware runs for which Gurobi has obtained a feasible incumbent within the corresponding \gls{CIM} workflow runtime, the \gls{CIM} achieves a lower objective in \num{149} comparisons (45.3\%), Gurobi in \num{88} comparisons (26.7\%), and the objectives are equal in \num{92} comparisons (28.0\%). Moreover, we observe that the \gls{CIM} tends to yield better objectives as the instance size increases, with a transition occurring around instance index \num{50} ($D_{\mathrm{CIM}}\approx\num{2000}$), as indicated in \cref{fig:solution_comparison_obj}. Based on the observed behavior, we use three approximate domains to structure the comparison; these domains provide a coarse separation of the data and are not intended to define sharp regime boundaries. The first domain comprises the smaller small-value instances up to index \num{50}. The second comprises the larger small-value instances from index \num{51} to \num{143}. The third domain comprises all large-value instances, with indices \num{144} to \num{188}.

For the smaller small-value instances (indices up to \num{50}), the \gls{CIM} achieves a lower objective in \num{41} of \num{221} comparisons (18.6\%), Gurobi in \num{88} comparisons (39.8\%), and the objectives are equal in \num{92} comparisons (41.6\%). For the larger small-value instances (indices \num{51} to \num{143}), the \gls{CIM} achieves a lower objective in all \num{107} available comparisons (100.0\%). For the large-value instances (indices \num{144} to \num{188}), only one comparison is available, which favors the \gls{CIM}.

To quantify this observation, we also consider the relative objective gap $G$, \cref{eqn:obj_gap}, which is presented in \cref{fig:solution_comparison_obj:g}. Across all \num{329} run-level comparisons, we have $\bar{G}=\num{0.146}\pm\num{0.217}$. In the smaller small-value domain (indices up to \num{50}), we have \num{221} comparisons with $\bar{G}=\num{0.006}\pm\num{0.029}$. In the larger small-value domain (indices \num{51} to \num{143}), we have \num{107} comparisons with a consistently positive gap $\bar{G}=\num{0.428}\pm\num{0.136}$. In the large-value domain (indices \num{144} to \num{188}), we have only one comparison with $G=\num{0.787}$.

\subsection{Relative Time}

\begin{figure}[ht!]
	\centering
    \begin{subfigure}{1.\textwidth}
    \centering
	\includegraphics[]{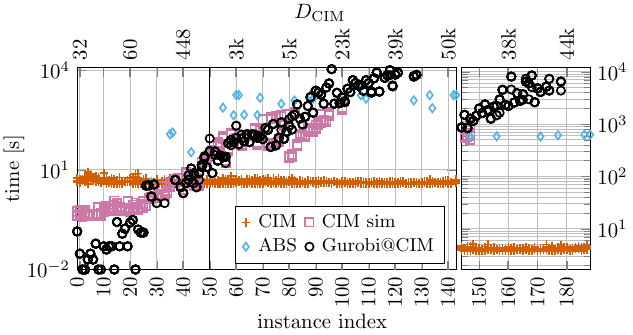}
    \caption{Workflow runtimes. For the physical \gls{CIM} and the \gls{CIM} simulator, we report the solver-workflow wall-clock time; for \gls{ABS}, the time until the incumbent solution was found; and for Gurobi, the time-to-target relative to the corresponding \gls{CIM} result. Censored Gurobi observations are omitted.}
    \label{fig:solution_comparison_time:all}
    \end{subfigure}
    \begin{subfigure}{1.\textwidth}
    \centering
	\includegraphics[]{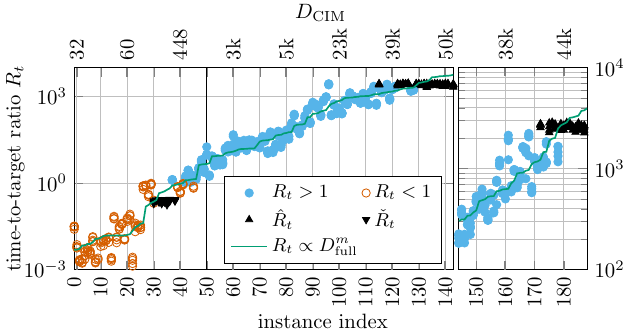}
    \caption{Time-to-target ratio $R_t$, \cref{eqn:Rt}, where $R_t>1$ favors the physical \gls{CIM}. Right-censored observations are shown at the lower bound $\hat{R}_t:=T_{\mathrm{max}}/t_{\mathrm{CIM}}$, and left-censored observations at the upper bound $\check{R}_t:=\SI{1}{\second}/t_{\mathrm{CIM}}$. A power-law fit $R_t\propto D_{\mathrm{full}}^m$ is shown for both small-value instances and large-value instances, respectively.}
    \label{fig:solution_comparison_time:rt}
    \end{subfigure}
    \caption{Runtime comparison for small-value (left) and large-value (right) instances. Bottom and top axes show the instance index and approximate number of \gls{CIM} decision variables $D_{\mathrm{CIM}}$, \cref{eqn:D:CIM}, respectively. The vertical line marks the crossover at instance index \num{50}.}
    \label{fig:solution_comparison_time}
\end{figure}

\Cref{fig:solution_comparison_time:all} provides a comparison of the runtimes. For the physical \gls{CIM} and the \gls{CIM} simulator, we report the solver-workflow wall-clock times. For \gls{ABS}, we report the time at which the incumbent solution was found. Each feasible \gls{CIM} run is matched to the single Gurobi run for the same instance. Censored Gurobi time-to-target observations are omitted from this direct runtime comparison.

The runtime of the physical \gls{CIM} workflow remains almost constant across all instances, with variations arising only from the postprocessing. For sufficiently large instances, the runtime of \gls{ABS} also becomes approximately size-independent, but consistently exceeds the \gls{CIM} runtime.

Over a broad range of instance sizes, the Gurobi time-to-target and the \gls{CIM} simulator workflow runtime show similar growth. Deviations are observed only for small instances up to index \num{25} ($D_{\mathrm{CIM}}\approx\num{100}$), where Gurobi is faster, and large instances with index \num{148} ($D_{\mathrm{CIM}}\approx\num{25000}$) onward, where the \gls{CIM} simulator fails to provide solutions, as mentioned above. At approximately instance index \num{50}, a crossover occurs, beyond which the runtimes of both Gurobi and the \gls{CIM} simulator exceed that of the physical \gls{CIM}. This crossover is also indicated in \cref{fig:solution_comparison_time} and is consistent with our previous observations, \cref{fig:solution_comparison_obj}.

To quantify this crossover, we report the time-to-target ratio $R_t$, \cref{eqn:Rt}, in \cref{fig:solution_comparison_time:rt}. For \num{149} comparisons from \num{20} small-value instances and \num{13} large-value instances, Gurobi does not reach the \gls{CIM} objective within $T_{\mathrm{max}}$; we plot the lower bound $\hat{R}_t:=T_{\mathrm{max}}/t_{\mathrm{CIM}}$ to indicate $R_t > \hat{R}_t$. Conversely, for \num{32} run-level comparisons from \num{8} small-value instances, the Gurobi time-to-target is unresolved below the \SI{1}{\second} temporal resolution; we plot the upper bound $\check{R}_t:=\SI{1}{\second}/t_{\mathrm{CIM}}$ to indicate $R_t < \check{R}_t$. Both types of bounds are shown for visualization only.

Among the uncensored observations, we observe the following results. Across all \num{674} run-level comparisons, we have $\bar{R}_t=\num{439.121}\pm\num{605.622}$. In the smaller small-value domain (indices up to \num{50}), we have \num{189} comparisons with $\bar{R}_t=\num{0.862}\pm\num{2.020}$. In the larger small-value domain (indices \num{51} to \num{143}), we have \num{331} comparisons with $\bar{R}_t=\num{522.04}\pm\num{671.88}$. In the large-value domain (instance index \num{144} to \num{188}), we have \num{154} comparisons with $\bar{R}_t=\num{798.77}\pm\num{507.31}$. Because $R_t$ spans several orders of magnitude, the reported means and standard deviations serve only as descriptive summaries of the uncensored observations and should not be interpreted as typical run-level values.

In all domains, the variance is large and the observations indicate approximately linear trends on the logarithmic scale. These trends suggest a systematic dependence of $R_t$ on problem size within the identified instance regions. Although the instance index provides a convenient visualization coordinate, it is an artificial ordering variable and has no direct physical meaning. However, the instances are approximately logarithmically spaced in the full-encoding size $D_{\mathrm{full}}$, such that $\log_{10}D_{\mathrm{full}}$ varies approximately linearly with the instance index, \cref{fig:instances}. This motivates replacing the index by $\log_{10}D_{\mathrm{full}}$ and fitting $\log_{10}R_t = m\log_{10}D_{\mathrm{full}}+c$ with slope $m\in\mathbb{R}$ and intercept $c\in\mathbb{R}$, corresponding to the power-law relation $R_t=10^c D_{\mathrm{full}}^m$. We perform an ordinary least-squares regression of $\log_{10}R_t$ against $\log_{10}D_{\mathrm{full}}$ using the individual run-level $R_t$ values, while the fitted values are displayed at the corresponding instance indices in \cref{fig:solution_comparison_time:rt}. Observations represented by either bound, $\hat{R}_t$ or $\check{R}_t$, are excluded from the regression fits.

For small-value instances (indices up to \num{143}), we obtain $m=\num{1.352}\pm\num{0.011}$ (slope and standard error) and $c=-\num{4.349}\pm\num{0.046}$ (intercept and standard error) with $R^2=\num{0.966}$ from \num{520} samples. For large-value instances (indices \num{144} to \num{188}), we obtain $m=\num{1.535}\pm\num{0.092}$ and $c=-\num{5.586}\pm\num{0.505}$ with $R^2=\num{0.646}$ from \num{154} samples. These fits are considered as descriptive summaries for the trend within the sampled benchmark set but are not further used for extrapolation or statistical hypothesis testing.

\subsection{Full Gurobi Time Limit}

\begin{figure}[ht!]
	\centering
    \begin{subfigure}{1.\textwidth}
    \centering
	\includegraphics[]{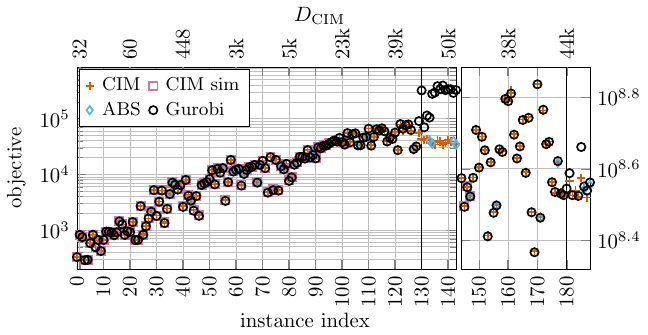}
    \caption{Final application-level objectives $O_{\mathrm{PAS}}$, \cref{eqn:PAS_objective}; smaller is better. The vertical lines mark the crossovers at instance indices \num{130} and \num{180}.}
    \label{fig:solution_comparison_full:obj}
    \end{subfigure}
    \begin{subfigure}{1.\textwidth}
    \centering
	\includegraphics[]{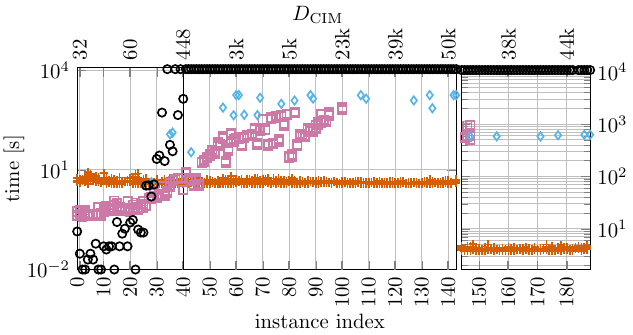}
    \caption{Runtimes corresponding to the reported solutions. Symbols are as in (a). The vertical line marks the crossover at instance index \num{40}.}
    \label{fig:solution_comparison_full:time}
    \end{subfigure}
    \caption{Final objective and runtime comparison for the physical \gls{CIM}, \gls{CIM} simulator, \gls{ABS}, and Gurobi. Unlike \cref{fig:solution_comparison_obj:all,fig:solution_comparison_time:all}, Gurobi results are shown at the end of each Gurobi run, independent of the \gls{CIM} workflow runtime. For \gls{ABS}, the runtime is the time at which the reported incumbent solution was found. Small-value and large-value instances are shown on the left and right, respectively; bottom and top axes show the instance index and approximate number of \gls{CIM} decision variables $D_{\mathrm{CIM}}$, respectively.}
    \label{fig:solution_comparison_full}
\end{figure}

In \cref{fig:solution_comparison_full}, we show a comparison of the resulting objectives and runtimes for which Gurobi is independently evaluated from the \gls{CIM} results. Gurobi is only restricted to the \SI{10800}{\second} time limit. The objectives and runtimes of the physical \gls{CIM}, the \gls{CIM} simulator, and \gls{ABS} are the same as in \cref{fig:solution_comparison_obj,fig:solution_comparison_time}.

First, we consider a run-level comparison of the objectives. Across all \num{851} feasible \gls{CIM} hardware runs for which a feasible Gurobi result is available, the \gls{CIM} achieves a lower objective in \num{145} comparisons (17.0\%), Gurobi in \num{614} comparisons (72.2\%), and the objectives are equal in \num{92} comparisons (10.8\%). However, we observe that this behavior is not uniform across all instance scales: for smaller instances, Gurobi generally reaches or improves upon the objectives obtained by the \gls{CIM}, whereas for larger instances the \gls{CIM} objectives are clearly superior. Hence, we define two domains for each instance class, as indicated in \cref{fig:solution_comparison_full:obj}: for the small-value instances, we distinguish smaller instances with indices up to \num{130} ($D_{\mathrm{CIM}}\approx\num{45000}$) from larger instances with indices \num{131} to \num{143}; for the large-value instances, we distinguish smaller instances with indices \num{144} to \num{180} ($D_{\mathrm{CIM}}\approx\num{45000}$) from larger instances with indices \num{181} to \num{188}.

For the \num{131} smaller small-value instances (indices up to \num{130}), comprising \num{591} feasible \gls{CIM} runs, Gurobi achieves a lower objective in \num{460} comparisons (77.8\%), the objectives are equal in \num{92} comparisons (15.6\%), and the \gls{CIM} achieves a lower objective in \num{39} comparisons (6.6\%). For the larger small-value instances (indices \num{131} to \num{143}), feasible results from both solvers are available for \num{12} instances, comprising \num{55} feasible \gls{CIM} runs. The \gls{CIM} achieves a lower objective than Gurobi in all \num{55} comparisons (100.0\%). For the \num{37} smaller large-value instances (indices \num{144} to \num{180}), comprising \num{181} feasible \gls{CIM} runs, Gurobi achieves a lower objective in \num{154} comparisons (85.1\%), while the \gls{CIM} achieves a lower objective in \num{27} comparisons (14.9\%), with no ties. For the larger large-value instances (indices \num{181} to \num{188}), feasible results from both solvers are available for \num{6} instances, comprising \num{24} feasible \gls{CIM} runs. The \gls{CIM} achieves a lower objective than Gurobi in all \num{24} comparisons (100.0\%). Across the two larger-instance domains, all \num{79} feasible \gls{CIM} runs achieve a lower objective than the corresponding final Gurobi result.

Across all \num{28} instances with feasible results from Gurobi and \gls{ABS}, each solver achieves a lower objective in \num{13} cases (46.4\%), while the objectives are equal in \num{2} cases (7.1\%). For the \num{18} overlapping smaller small-value instances (indices up to \num{130}), Gurobi achieves a lower objective in \num{13} cases (72.2\%), \gls{ABS} in \num{3} cases (16.7\%), and the objectives are equal in \num{2} cases (11.1\%). In contrast, for all \num{4} overlapping larger small-value instances (indices \num{131} to \num{143}), \gls{ABS} achieves a lower objective than Gurobi. For the large-value instances, feasible results from both solvers are available for only \num{6} instances; \gls{ABS} achieves a lower objective in all of them.

Regarding the runtime, Gurobi solves the smallest instances very quickly, typically within less than one second. Around instance index \num{25}, the Gurobi runtime begins to increase markedly and subsequently approaches the imposed time limit. Individual instances already reach the time limit in this transition region, and from instances with an index larger than \num{40}, as indicated in \cref{fig:solution_comparison_full:time}, all Gurobi runs reach the imposed limit.

\subsection{Repair Heuristic}

The physical \gls{CIM} returns spin configurations for the hardware-oriented Ising formulation, \cref{eqn:CIM:H}. After resolving the global gauge using the auxiliary spins and converting the problem spins back to binary variables, \cref{eqn:qubo_to_ising}, the resulting solution candidates do not necessarily satisfy the \gls{PAS} constraints. We therefore postprocess each decoded candidate using a repair heuristic that maps it to a feasible production schedule.

\begin{figure}[ht!]
    \centering
	\includegraphics[]{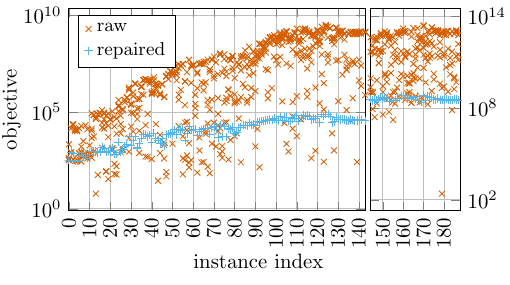}
    \caption{Characterization of the \gls{CIM} candidates before and after feasibility restoration. The raw \gls{CIM} spins are decoded to binary variables and evaluated using the \gls{QUBO} objective $O_{\mathrm{QUBO}}$, \cref{eqn:QUBO_objective}, with the fixed reference choice $\lambda_1:=\lambda_2:=\lambda_3:=1$. After application of the repair heuristic, the resulting feasible schedules are evaluated using the application-level objective $O_{\mathrm{PAS}}$, \cref{eqn:PAS_objective}. The change in the plotted value therefore reflects both the elimination of constraint violations and changes in the application-level objective during feasibility restoration. The plot distinguishes between small-value instances (left) and large-value instances (right).}
    \label{fig:pp:cim}
\end{figure}

\Cref{fig:pp:cim} characterizes the candidates before and after this feasibility-restoration step. To evaluate the decoded raw candidates in terms of the original \gls{PAS} formulation, we use the \gls{QUBO} objective $O_{\mathrm{QUBO}}$, \cref{eqn:QUBO_objective}, with the fixed reference choice $\lambda_1:=\lambda_2:=\lambda_3:=1$. With this choice, the raw score consists of the application-level objective $O_{\mathrm{PAS}}$, \cref{eqn:PAS_objective}, and a penalty contribution, providing a common diagnostic measure of objective quality and constraint violations before repair. For a repaired candidate $x$, all penalty terms vanish by construction, such that $O_{\mathrm{QUBO}}(x) = O_{\mathrm{PAS}}(x)$. We therefore report the repaired candidates directly in terms of the application-level objective $O_{\mathrm{PAS}}$, \cref{eqn:PAS_objective}.

The raw candidates in \cref{fig:pp:cim} exhibit a broader spread of reference values than the application-level objectives obtained after repair. The repair heuristic maps this diverse set of decoded candidates into the feasible \gls{PAS} subspace, where the resulting objective values are more tightly concentrated for a given instance. The numerical difference between the raw and repaired values combines the removal of the penalty terms with any change in $O_{\mathrm{PAS}}$ required to restore feasibility.

The corresponding analysis for the \gls{CIM} simulator is provided in \extref{app:repair heuristic}. Additional analyses in \extref{app:repair heuristic} assess the extent to which the final schedule quality originates from the repair heuristic itself. For this purpose, the same repair procedure is applied to random spin configurations (drawn from a uniform distribution) and the resulting schedules are compared with those obtained from \gls{CIM} hardware samples. The analysis shows that repaired \gls{CIM} candidates yield lower application-level objectives than repaired random candidates in the large majority of comparisons. Specifically, when the random baseline is the best repaired solution from \num{1000} independently sampled candidates for each \gls{CIM} run, the repaired \gls{CIM} result has a lower application-level objective in \num{739} of \num{855} comparisons (86.4\%), with \num{87} ties (10.2\%) and only \num{29} random-baseline wins (3.4\%). 

We can further refine this analysis by distinguishing between smaller instances up to instance index \num{50} ($D_{\mathrm{CIM}}\approx\num{2000}$) and larger instances with instance index \num{51} and higher (including both small-value and large-value instances). For smaller instances, we find a lower application-level objective in \num{108} of \num{221} comparisons (48.9\%), with \num{87} ties (39.4\%) and only \num{26} random-baseline wins (11.8\%). For larger instances, we find a lower application-level objective in \num{631} of \num{634} comparisons (99.5\%), with no ties (0.0\%) and only \num{3} random-baseline wins (0.5\%). This comparison indicates that the \gls{CIM} solution candidates exhibit substantial structure that benefits the repair heuristic relative to unstructured Bernoulli inputs, especially for larger instances.

\section{Discussion} \label{sec:discussion}

The benchmark on the \gls{PAS} use case reveals a clear scale-dependent performance of the evaluated solver workflows. To compare the physical \gls{CIM} with Gurobi, we use two complementary measures that separate solution quality from the time required to obtain it. First, we compare the final \gls{CIM} objective with the best Gurobi incumbent available after the same elapsed solver-workflow time of $t_{\mathrm{CIM}}$, \cref{eqn:cim_total_time}. The relative objective gap $G$, \cref{eqn:obj_gap}, answers which solver has produced the better feasible \gls{PAS} schedule within the same time budget: $G>0$ indicates a lower objective for the \gls{CIM}. Second, the time-to-target analysis reverses the comparison. The ratio $R_t$, \cref{eqn:Rt}, directly compares the time required by the two workflows to reach the \gls{CIM} objective. Thus, $R_t>1$ indicates a time-to-target advantage of the \gls{CIM} workflow relative to Gurobi.

Both measures indicate a crossover with increasing problem size, \cref{fig:solution_comparison_obj,fig:solution_comparison_time}, although they provide complementary evidence and are not available for the same set of comparisons. For the smaller small-value instances (indices up to \num{50}), the \gls{CIM} achieves a lower objective in 18.6\% of the comparisons, Gurobi in 39.8\%, and in 41.6\% of the comparisons, the objectives are equal. The relative objective gap is centered close to zero, $\bar{G}=\num{0.006}\pm\num{0.029}$. For the larger small-value instances (indices \num{51} to \num{143}), among the comparisons for which Gurobi has produced a feasible incumbent by the corresponding \gls{CIM} workflow runtime, the \gls{CIM} consistently achieves a lower objective, therefore the relative objective gap is consistently positive with $\bar{G}=\num{0.428}\pm\num{0.136}$. For the large-value instances (indices \num{144} to \num{188}), only one matched-time objective-gap observation $G=\num{0.787}$ is available.

The time-to-target analysis provides broader evidence for the crossover: for all uncensored observations beyond index \num{50}, $R_t>1$, while additional observations are right-censored because Gurobi does not reach the corresponding \gls{CIM} objective within the imposed time limit. Across the complete small-value series (indices up to \num{143}), the uncensored time-to-target ratios follow the descriptive relation $R_t\propto D_{\mathrm{full}}^{1.352}$ with $R^2=\num{0.966}$, while for the large-value instances the corresponding relation is $R_t\propto D_{\mathrm{full}}^{1.535}$ with $R^2=\num{0.646}$. These fits describe an empirical dependence of $R_t$ on problem size, with fitted exponents above unity over the sampled uncensored observations. They do not establish an asymptotic scaling law or determine the location of the crossover. Taken together, the objective-gap and time-to-target analyses indicate a transition around instance index \num{50} for this benchmark sequence: for larger instances, the \gls{CIM} increasingly reaches solution qualities that require substantially longer Gurobi runtimes, while matched-time comparisons favor the \gls{CIM} wherever a Gurobi incumbent is available.

The Gurobi runs continued to the full \SI{10800}{\second} limit clarify the nature of the observed advantage, \cref{fig:solution_comparison_full}. The Gurobi runtime remains below one second through instance index \num{25} and begins to increase markedly from approximately index \num{26}. Individual runs already reach the imposed limit at indices \num{34}, \num{37}, and \num{39}, and from index \num{41} onward every Gurobi run reaches the full time limit. The final objective comparison nevertheless depends strongly on the instance scale. For small-value instances with indices up to \num{130}, Gurobi achieves a lower objective in 77.8\% of the run-level comparisons, the \gls{CIM} in 6.6\%, and the objectives are equal in 15.6\%. Similarly, for large-value instances with indices \num{144} to \num{180}, Gurobi achieves a lower objective in 85.1\% of the comparisons and the \gls{CIM} in 14.9\%, with no ties. Together with the time-to-target analysis, these results show that after the crossover around index \num{50}, the initial advantage of the \gls{CIM} is predominantly a runtime advantage: Gurobi can still match or improve upon many \gls{CIM} solutions when allowed to continue substantially beyond the corresponding \gls{CIM} workflow runtime. A different regime is observed for the highest-index instances. For small-value instances with indices \num{131} to \num{143} and large-value instances with indices \num{181} to \num{188}, Gurobi fails to reach the objective of every feasible \gls{CIM} run within the full \SI{10800}{\second} limit. Consequently, only a lower bound on $R_t$ can be determined for these runs. In this regime, the \gls{CIM} therefore combines a time-to-target advantage with a solution-quality advantage that persists at the end of the available Gurobi runtime.

The \gls{CIM} simulator provides an additional reference for the physical computation. Where the simulator returns feasible solutions, its final objectives are generally comparable to those of the physical \gls{CIM}, \cref{fig:solution_comparison_obj:all}, with a minor relative advantage of \num{0.3}\% from the hardware. Its runtime, however, increases markedly with problem size, and it no longer provides solutions for the larger instances due to numerical instabilities. The physical \gls{CIM} execution time is fixed by the prescribed number of cavity round trips and is therefore independent of problem size. However, the \gls{CIM} workflow time is not strictly constant due to the classical postprocessing. The comparison therefore allows us to distinguish between two properties that are easily conflated: the physical and simulated implementations can produce solutions of similar quality when both can be evaluated, while the computational cost of the numerical \gls{CIM} implementation used here grows strongly with problem size and eventually becomes affected by numerical instabilities.

The repair heuristic forms an important component of the \gls{CIM} workflows. Raw \gls{CIM} configurations do not necessarily correspond to feasible \gls{PAS} schedules, and the reported application-level objectives are obtained after feasibility restoration. The effect of feasibility restoration on the diagnostic score varies considerably between samples and instances, \cref{fig:pp:cim}. The change between the raw and repaired values reflects both the elimination of constraint violations and any accompanying change in the application-level objective required to restore feasibility. However, applying the same repair procedure to random spin configurations results in inferior schedules compared with repaired \gls{CIM} samples in the overwhelming majority of comparisons. Even against the best of \num{1000} repaired random candidates, the \gls{CIM} result is strictly better in 86.4\% of comparisons and no worse in 96.6\%. If we restrict this comparison to instance indices \num{51} and higher, the \gls{CIM} result is strictly better in 99.5\% of comparisons. Thus, based on this comparison, the quality obtained after repair depends substantially on the candidate supplied to the heuristic rather than on the repair procedure alone, especially for larger instances. However, this result does not imply that \gls{CIM}-generated spins are uniquely suited as inputs to the heuristic; other structured spin-generation methods may provide similarly effective starting points. Identifying such alternative heuristics is beyond the scope of the present work.

All workflows are evaluated using the same feasible \gls{PAS} objective, which permits an application-level comparison, but the optimization landscapes explored by the solvers are not identical. 

In particular, the cyclic sequence penalty and the centered cyclic setup objective in the \gls{CIM}-oriented Ising model introduce a preference for using fewer machines, and coefficient normalization and rounding modify the relative resolution of the Ising couplings. Against this background, the comparison with \gls{ABS} provides an additional perspective on the attainable application-level solution quality. On the overlapping subset of instances, \gls{ABS} yields slightly lower objectives than the physical \gls{CIM}: for all \num{26} instances for which feasible results are available from both approaches, the reported \gls{ABS} objective is lower than the best objective obtained from the physical \gls{CIM}, with a mean relative improvement of approximately 1\%. However, \gls{ABS} is evaluated in a much longer runtime regime, resulting in a different trade-off between solution quality and runtime.

Overall, the experiments demonstrate that a \num{50256}-spin \gls{CIM} can be integrated into an end-to-end workflow for a constrained industrially motivated scheduling problem and can reach a favorable runtime-quality regime in direct comparison with Gurobi. For the largest benchmark instances, this regime combines a time-to-target advantage with a final solution-quality advantage after the full Gurobi runtime limit. Furthermore, the benchmark shows that the practical performance of physical Ising solvers cannot be characterized by the system stability or spin count alone. It emerges from the co-design of the use case modeling, Ising representation, physical sampling process, and classical postprocessing. Improving and benchmarking these workflow components is therefore as important as scaling the physical optimizer itself when assessing the role of \glspl{CIM} in real-world combinatorial optimization.

%% file: acknowledgements.tex
The authors thank Koji Nakano for running the ABS experiments on a workstation at Hiroshima University.

%% file: appendix.tex
\appsection{PAS Problem} \label{app:pas}

The \gls{PAS} problem and its optimization objective are introduced in \extref{sec:pas}. In this section, we provide additional details on the structure of a \gls{PAS} instance and on the generation of the synthetic benchmark instances used throughout this work. We first illustrate the instance representation and the resulting combinatorial solution space using a small example, and then describe the procedure used to construct the \num{189} benchmark instances.

\subsection{Instance Representation} \label{app:representation}

\begin{figure}[ht!]
	\centering
    \begin{subfigure}{1.\textwidth}
    \centering
	\includegraphics[]{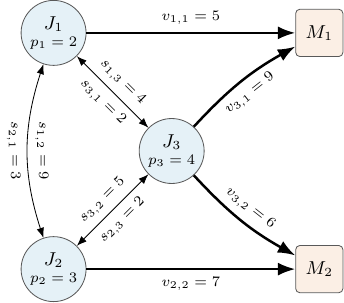}
	\caption{\gls{PAS} instance represented as an attributed graph with three job nodes ($J_1$, $J_2$, and $J_3$) and two machine nodes ($M_1$ and $M_2$). Job nodes carry the processing times $p_j$, job-to-machine edges indicate eligible assignments and carry the process values $v_{j,m}$, and job-to-job relations encode the sequence-dependent setup times $s_{i,j}$ and $s_{j,i}$.}
    \label{fig:pas:inst}
    \end{subfigure}
    \begin{subfigure}{1.\textwidth}
    \centering
	\includegraphics[]{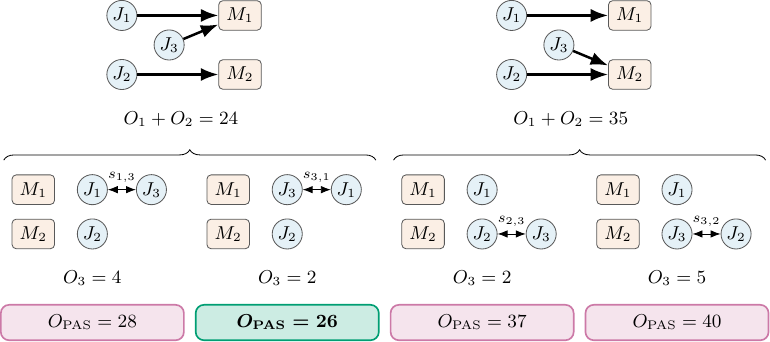}
	\caption{Complete set of feasible schedules for the toy instance. The two possible machine assignments determine the assignment-dependent objective contribution $O_1+O_2$. For each assignment, the two possible job orders determine the sequence-dependent setup contribution $O_3$. The resulting application-level objectives $O_{\mathrm{PAS}}=O_1+O_2+O_3$ are shown below each schedule, with the minimum highlighted.}
    \label{fig:pas:sol}
    \end{subfigure}
    \caption{Illustration of the structure and combinatorial solution space of a toy \gls{PAS} instance with three jobs and two machines. (a) Instance data in graph representation. (b) Corresponding feasible schedules and objectives.}
    \label{fig:pas}
\end{figure}

To complement the formal problem definition in \extref{sec:pas}, \cref{fig:pas} illustrates two aspects of a \gls{PAS} instance using a toy problem with three jobs and two machines. First, \cref{fig:pas:inst} shows how the instance data can be represented as an attributed graph. Second, \cref{fig:pas:sol} shows the resulting combinatorial possibilities and illustrates how assignment and sequencing contribute separately to the application-level objective. The toy instance is introduced solely for illustration and is not part of the benchmark instance set used in the numerical experiments.

In the graph representation from \cref{fig:pas:inst}, each job is represented by a job node ($J_1$, $J_2$, and $J_3$), and each machine by a machine node ($M_1$ and $M_2$). The job nodes carry the processing times $p_j$ as node attributes. Directed job-to-machine edges represent eligible assignments $m\in\mathcal{E}_j$ and carry the corresponding process values $v_{j,m}$, while directed edges between pairs of job nodes carry the sequence-dependent setup times $s_{i,j}$ and $s_{j,i}$.

\Cref{fig:pas:sol} illustrates the two combinatorial layers of the \gls{PAS} problem. First, jobs are assigned to eligible machines, which determines the load-balancing and process-value contributions $O_1+O_2$. Second, the jobs assigned to each machine are ordered, which determines the setup-time contribution $O_3$. In the example, $J_1$ and $J_2$ are each eligible for only one machine, whereas $J_3$ can be assigned to either machine. Consequently, there are two feasible machine assignments and, for each assignment, two possible orders of the two jobs sharing a machine, resulting in four feasible schedules.

At a more abstract level, the same assignment-and-sequencing structure relates the \gls{PAS} problem to variants of the \gls{VRP}. In this analogy, machines correspond to vehicles and jobs correspond to destinations. The task is then to assign each destination to one vehicle and to determine the order in which each vehicle visits its assigned destinations. Compared with a standard \gls{VRP}, the present problem has an additional load-balancing component: the objective does not only depend on the sequence-dependent transition costs between jobs, but also on the total processing load assigned to each machine. As a result, the quality of a solution depends both on the individual routes and on the global distribution of jobs across machines. Furthermore, the fleet is heterogeneous, vehicles do not need to return to the depot, and the distance costs are not based on Euclidean geometry.

\subsection{Instance Generation} \label{app:instances}

As introduced in \extref{sec:pas}, each problem instance is defined by the number of jobs $J \in \mathbb{N}$, the number of machines $M \in \mathbb{N}$, the processing times $p_j \in \mathbb{N}$, the setup times $s_{i,j} \in \mathbb{N}$, and the process values $v_{j,m} \in \mathbb{N}$. To obtain a benchmark set spanning a broad range of problem sizes and coefficient scales, these quantities are generated as follows:
\begin{enumerate}
    \item Select the number of jobs $J \geq 1$, the number of machines $M \geq 1$, and a non-empty value range $S \subset \mathbb{N}$.
    \item The coefficients $p_j$, $v_{j,m}$, and $s_{i,j}$ are all drawn from the same uniform distribution with support $S$:
    \begin{equation}
        p_j, v_{j,m}, s_{i,j} \sim \text{uniform}(S) \,\forall\, i, j \in \mathcal{J}, i \neq j \,\forall\, m \in \mathcal{M}.
    \end{equation}
    \item The sets of eligible machines $\mathcal{E}_j$ are determined by first drawing the cardinality from a uniform distribution with support $[1,M]$,
    \begin{equation}
        e_j \sim \text{uniform}(\{1,\dots,M\}) \,\forall\, j \in \mathcal{J},
    \end{equation}
    and then drawing a subset from the set of all machines $\mathcal{M}$ with the respective cardinality,
    \begin{equation}
        \mathcal{E}_j \sim \text{uniform}(\{ A \subseteq \mathcal{M} \mid |A| = e_j \}) \,\forall\, j \in \mathcal{J}.
    \end{equation}
\end{enumerate}

In summary, the degrees of freedom for the instance creation are the number of jobs $J$, the number of machines $M$, and the value range $S$. For the first two, we choose a selection of hand-picked values to achieve a broad range of instance sizes from small to large. Regarding the value range $S$, we consider the two variants $S := \{2,\dots,9\}$ and $S := \{50,\dots,999\}$ to realize two distinctly different coefficient-scale ranges. In total, we generate \num{189} instances with the following specifications: 
\begin{enumerate}
    \item \num{144} so-called \emph{small-value instances} with $S := \{2,\dots,9\}$, and selected numbers of jobs $\num{6} \leq J \leq \num{275}$ and machines $\num{2} \leq M \leq \num{55}$.
    \item \num{45} so-called \emph{large-value instances} with $S := \{50,\dots,999\}$, and selected numbers of jobs $\num{175} \leq J \leq \num{265}$ and machines $\num{22} \leq M \leq \num{53}$.
\end{enumerate}

An overview of all considered \num{189} instances is shown in \extref{fig:instances}, where each instance is identified by a unique index ranging from \num{0} to \num{188}. The instance indices are assigned according to the number of optimization variables $D_{\mathrm{full}}$, \extref{eqn:D:full}. Instances are ordered in ascending $D_{\mathrm{full}}$, with the ordering performed separately for the small-value and large-value instance classes. The instances are indexed consecutively, with the indices of the large-value instances (instance indices \num{144} to \num{188}) continuing from those of the small-value instances (instance indices \num{0} to \num{143}). \Cref{tab:instance-solver-runs} reports all instance indices with job numbers, machine numbers, and optimization variables $D_{\mathrm{full}}$.

The benchmark deliberately includes one small-value instance (index \num{142}) and one large-value instance (index \num{188}) whose effective spin requirements $D_{\mathrm{CIM}}+N_{\mathrm{aux}}$ slightly exceed the available capacity $N_{\mathrm{CIM}}$. Specifically, instance \num{142} requires \num{50255} spins and instance \num{188} requires \num{50256} spins. We retain these two boundary instances to represent the hardware-capacity limit for both instance families. We solve them both with Gurobi and \gls{ABS}.

\appsection{Linear Field} \label{app:auxiliary spins}

In \extref{sec:cim-oriented ising model}, the linear field $h^{(i)}$ of each component $E'_i(\sigma)$, \extref{eqn:component_with_field}, is replaced by quadratic couplings to $N_{\mathrm{aux}}$ auxiliary spins $\sigma'_a$ according to \extref{eqn:hk}, which results in an expression
\begin{align} \label{eqn:Ehk}
    \tilde{E}_i(\sigma,\sigma') := \sum_{k,l=1}^{D}J^{(i)}_{k,l}\sigma_k\sigma_l+\sum_{k=1}^{D}\sum_{a=1}^{N_{\mathrm{aux}}}H^{(i)}_{k,a}\sigma_k\sigma'_a-\sum_{a,b=1}^{N_{\mathrm{aux}}}F^{(i)}_{a,b} \sigma'_a \sigma'_b.
\end{align}
The field-to-auxiliary couplings $H^{(i)}_{k,a}$ are chosen such that \extref{eqn:hk} is fulfilled. The auxiliary spins are coupled ferromagnetically through $F^{(i)}_{a,b}$, which favors configurations in which they share a common orientation. Here, we provide further details of this auxiliary-spin encoding. 

We first justify the choice of the global scaling factor $c$ introduced in \extref{eqn:CIM_objective:E,eqn:CIM_objective:f}. After collecting equal monomials and using $x_k^2=x_k$ for binary variables, each component $E_i(x)$, \extref{eqn:CIM_objective:E}, can be written
in the general form
\begin{align}
   E_i(x) = c \left[ q_0^{(i)} +\sum_{k=1}^{D} a_k^{(i)} x_k +\sum_{1\leq k<l\leq D} b_{k,l}^{(i)} x_k x_l \right],
\end{align}
with integer coefficients $q_0^{(i)},a_k^{(i)},b_{k,l}^{(i)}\in\mathbb{Z}$.
The integrality follows from the integer-valued problem parameters and target values used in the six components. Applying the binary-to-spin transformation, \extref{eqn:qubo_to_ising}, gives
\begin{align}
    E'_i(\sigma) = \frac{c}{4} \sum_{1\leq k<l\leq D} b_{k,l}^{(i)}\sigma_k\sigma_l + \sum_{k=1}^{D} \left[ \frac{c}{2}a_k^{(i)} +\frac{c}{4} \left( \sum_{l<k} b_{l,k}^{(i)} +\sum_{l>k} b_{k,l}^{(i)} \right) \right]\sigma_k,
\end{align}
where we omit the constant offset. Consequently, the linear
coefficient of spin $k$ is
\begin{align} \label{eqn:field_even}
    h_k^{(i)} = \frac{c}{4} \left[ 2a_k^{(i)} +\sum_{l<k} b_{l,k}^{(i)} +\sum_{l>k} b_{k,l}^{(i)} \right].
\end{align}
The expression in square brackets is integer-valued. To guarantee $h_k^{(i)}\in 2\mathbb{Z}$ independently of the particular integer coefficients of a component, we therefore require $c/4\in 2\mathbb{Z}$, or equivalently $c\in 8\mathbb{N}$. We use the smallest positive choice $c:=\num{8}$ throughout our evaluations.

Let $i \in \{1,\dots,6\}$ be a fixed component index. For all components, we use the same set of auxiliary spins. Consider first the subspace in which all auxiliary spins are aligned, such that $\sigma'_a=g \,\forall\, a \in \{1,\dots,N_{\mathrm{aux}}\}$ with $g\in\{-1,+1\}$ and hence $g^2=1$. Then, \cref{eqn:Ehk} reads
\begin{align}
    \tilde{E}_i(\sigma,g) = \sum_{k,l=1}^{D}J^{(i)}_{k,l}\sigma_k\sigma_l+g\sum_{k=1}^{D}\sum_{a=1}^{N_{\mathrm{aux}}}H^{(i)}_{k,a}\sigma_k-\sum_{a,b=1}^{N_{\mathrm{aux}}}F^{(i)}_{a,b} = E'_i(g\sigma)-\sum_{a,b=1}^{N_{\mathrm{aux}}}F^{(i)}_{a,b}.
\end{align}
The final term is independent of the problem-spin configuration and therefore represents only a constant energy offset within the aligned auxiliary-spin subspace. Consequently, the original Ising configuration is recovered by multiplying all problem spins by the common auxiliary-spin orientation $g$. The auxiliary-spin construction therefore reproduces the original Ising energy within the fully aligned auxiliary-spin subspace, up to a constant offset, while introducing the global symmetry $(\sigma,\sigma')\rightarrow(-\sigma,-\sigma')$. Within the solver workflow, the orientation $g$ is determined from the majority of the auxiliary spins. An exactly tied auxiliary majority is decoded as $g=1$.

The field-to-auxiliary couplings $H^{(i)}_{k,a}$ are chosen to distribute each field coefficient $h^{(i)}_k \in 2\mathbb{Z}$, \cref{eqn:field_even}, as evenly as possible over the $N_{\mathrm{aux}}$ auxiliary spins while satisfying \extref{eqn:hk}. Specifically, for each original spin $k$, let $q_k$ and $r_k$ denote the quotient and remainder obtained by dividing $h^{(i)}_k/2$ by $N_{\mathrm{aux}}$, respectively, such that
\begin{align}
    \frac{h_k^{(i)}}{2} = q^{(i)}_k N_{\mathrm{aux}}+r^{(i)}_k
\end{align}
with
\begin{align}
    q^{(i)}_k := \left\lfloor \frac{h^{(i)}_k}{2N_{\mathrm{aux}}} \right\rfloor
\end{align}
and $0 \leq r^{(i)}_k < N_{\mathrm{aux}}$. For $r^{(i)}_k>0$, we draw $r^{(i)}_k$ random but different auxiliary-spin indices from $\{1,\dots,N_{\mathrm{aux}}\}$ and collect them in the set $R^{(i)}_k \subset \{1,\dots,N_{\mathrm{aux}}\}$, \ie, $|R^{(i)}_k|=r^{(i)}_k$. For $r^{(i)}_k=0$, we define $R^{(i)}_k=\emptyset$. Then, we define
\begin{align}
    H^{(i)}_{k,a} := 2 q^{(i)}_k + \begin{cases} 2, & \text{if } a\in R^{(i)}_k \\ 0, & \text{if } a\not\in R^{(i)}_k.  \end{cases}
\end{align}
The indices contained in $R^{(i)}_k$ are selected randomly. By construction, the resulting couplings satisfy
\begin{align}
    \sum_{a=1}^{N_{\mathrm{aux}}} H^{(i)}_{k,a} &= 2N_{\mathrm{aux}}q^{(i)}_k+2r^{(i)}_k=h^{(i)}_k.
\end{align}
Which indices are chosen for $R^{(i)}_k$ only determines how the field contribution is distributed among the auxiliary spins and does not change the encoded field coefficient $h^{(i)}_k$.

To favor a common orientation of the auxiliary spins, they are coupled all-to-all ferromagnetically. We define
\begin{align} \label{eqn:Fab}
    F^{(i)}_{a,b} := \frac{\lambda_{\mathrm{aux}}}{6 f_i} \left(1-\delta_{a,b}\right),
\end{align}
with ferromagnetic interaction strength $\lambda_{\mathrm{aux}}>0$. Here, $\delta_{a,b}$ denotes the Kronecker delta.

\appsection{Solver Configuration} \label{app:configuration}

In this section, we describe the specific configuration and implementation of the solvers from \extref{sec:solvers}. The configurations of all solvers were fixed before the reported benchmark runs and were not re-tuned based on the reported results.

\subsection{CIM Hardware}

\begin{figure}[ht!]
	\centering
	\includegraphics[]{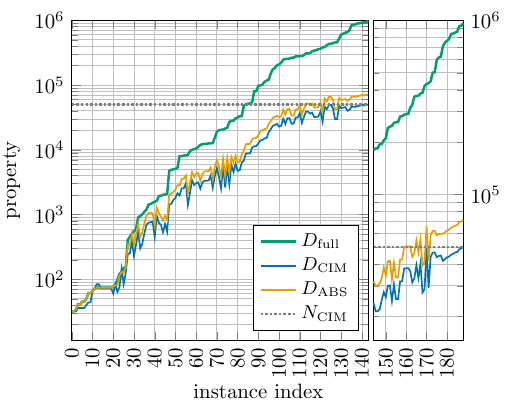}
	\caption{The total number of optimization variables $D_{\mathrm{full}}$, \extref{eqn:D:full}, in comparison with the number of optimization variables for restricted time windows: $D_{\mathrm{CIM}}$, \extref{eqn:D:CIM}, is the number of optimization variables for the \gls{CIM} excluding auxiliary spins and $D_{\mathrm{ABS}}$, \cref{eqn:D:ABS}, is the number of optimization variables for \gls{ABS}. We also show the number of available \gls{CIM} spins $N_{\mathrm{CIM}}$. The plot distinguishes between small-value instances (left) and large-value instances (right).}
	\label{fig:num_vars}
\end{figure}

The instance parameters are randomized according to the method described in \cref{app:instances}. As presented in \cref{app:expected qubo energy}, it can be shown that the expected objective for the corresponding distribution of instances becomes optimal for a balanced assignment of jobs to machines. For the time slots, we therefore choose $T_m(l)$, \extref{eqn:Tm}, with cutoff parameter $l:=\num{1.5}$. The resulting number of decision variables $D_{\mathrm{CIM}}$, \extref{eqn:D:CIM}, is shown in \cref{fig:num_vars,tab:instance-solver-runs}. Note that for five smaller instances (instance indices \num{10}, \num{12}, \num{13}, \num{21}, and \num{24}), $T_m(l=\num{1.5})>J_m$ and therefore $D_{\mathrm{CIM}}>D_{\mathrm{full}}$.

The target values can be defined in a similar spirit as \extref{eqn:Tm}. For the desired processing load, we choose
\begin{align}
    p_{\mathrm{target}} := \left\lfloor \frac{J}{M} \bar{p} \right\rceil
\end{align}
with mean processing time
\begin{align}
    \bar{p} := \frac{1}{J} \sum_{j \in \mathcal{J}} p_{j}.
\end{align}
Here, $\lfloor\cdot\rceil$ denotes a rounding to the nearest integer. For the expected value center, we choose
\begin{align}
    v_{\mathrm{target}} := \left\lfloor \frac{\sum_{\substack{j \in \mathcal{J}\\m \in \mathcal{E}_j}} v_{j,m}}{\sum_{m \in \mathcal{M}} J_m } \right\rceil.
\end{align}
Finally, for the expected setup time center, we choose
\begin{align}
    s_{\mathrm{target}} := \left\lfloor \frac{1}{J(J-1)} \sum_{\substack{i,j \in \mathcal{J}\\i \neq j}} s_{i,j} \right\rceil.
\end{align}
The rounding is applied in order to arrive at integer coefficients, which is exploited for the linear term elimination.

Based on an empirical evaluation of preliminary tests, we set the remaining factors to $\alpha := 120$, $R := 4/\bar{p}^2$, $\lambda_1:=1/2$, $\lambda_2:=\lambda_3:=4$, and $\lambda_{\mathrm{aux}}=1$, respectively. We deliberately choose small penalty weights to avoid that the energy landscape is dominated by the penalties.

\begin{figure}[ht!]
	\centering
	\includegraphics[]{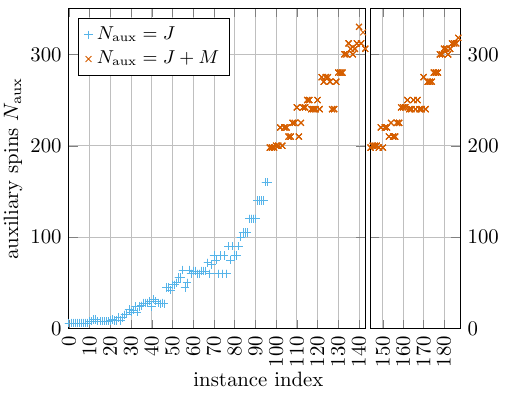}
	\caption{Number of auxiliary spins $N_{\mathrm{aux}}$ for the \gls{CIM}. The auxiliary-spin choice is also listed in \cref{tab:auxiliary-spin-choices}.}
	\label{fig:num_spins}
\end{figure}

The number of auxiliary variables is empirically chosen as $N_{\mathrm{aux}} \in \{J, J+M\}$ with $N_{\mathrm{aux}}=J$ for smaller instances (instance index \num{0} to \num{96}) and $N_{\mathrm{aux}}=J+M$ for larger instances (instance index \num{97} to \num{188}). In \cref{tab:auxiliary-spin-choices,fig:num_spins}, we report the auxiliary-spin choice and corresponding value of $N_{\mathrm{aux}}$ for each instance. The effective number of optimization variables for the \gls{CIM} is $D_{\mathrm{CIM}}+N_{\mathrm{aux}}$.

\begin{table}[ht!]
\centering
\caption{Auxiliary-spin choices used in the \gls{CIM} hardware experiments. The resulting number of auxiliary spins $N_{\mathrm{aux}}$ is also plotted in \cref{fig:num_spins}.} \label{tab:auxiliary-spin-choices}
\begin{tabular}{p{0.5\linewidth}c}
\toprule
Instance indices & Auxiliary-spin choice \\
\midrule
0--96 & $J$ \\ 
97--188 & $J+M$ \\
\bottomrule
\end{tabular}
\end{table}

For the \gls{CIM} quality filter, we follow the monitor-problem approach of Ref.~\cite{takesue2025}. Specifically, we reserve \num{32} computational spins for a fixed signed MaxCut instance that is embedded alongside the \gls{PAS} problem. The fixed symmetric coupling matrix of the MaxCut instance is denoted by $J_{\mathrm{quality}} \in \mathbb{Z}^{32 \times 32}$. The quality-check block has no couplings to the \gls{PAS} blocks and therefore does not modify the corresponding \gls{PAS} Hamiltonian or require an additional hardware execution. Each returned \gls{CIM} sample contains exactly one spin configuration $s_{\mathrm{quality}} \in \{-1,+1\}^{32}$ within the quality-check block, which is used to evaluate the corresponding cut $c(s_{\mathrm{quality}}) := \frac{1}{4} ( \mathbf{1}^{\intercal} J_{\mathrm{quality}} \mathbf{1} - s_{\mathrm{quality}}^{\intercal} J_{\mathrm{quality}} s_{\mathrm{quality}} )$. For this fixed monitor instance, the known optimum is $\max_{s \in \{-1,+1\}^{32}}{c(s)} = \num{44}$. A hardware sample is retained if $c(s_{\mathrm{quality}}) \geq 0$. This choice is based on empirical evaluations. If several block-diagonal copies of the \gls{PAS} problem are embedded in the same hardware run, the quality-check decision is applied jointly to all $n_{\mathrm{copy}}$ copies belonging to that sample, \extref{sec:solvers:cim hardware}. The filter serves as an indicator of the overall hardware run quality and does not evaluate the quality of the \gls{PAS} solution itself.

\subsection{CIM Simulator}

The \gls{CIM} simulator numerically emulates the measurement-feedback dynamics of a \gls{DOPO}-based Ising machine. Each Ising spin is represented by two oscillator quadratures, equivalently written as a complex amplitude $a_k=c_k+\mathrm{i}s_k$, where $c_k$ denotes the in-phase quadrature used for spin readout and $s_k$ the orthogonal quadrature. The quadratures are initialized as $c_k=s_k=0$ and evolve under nonlinear gain and saturation dynamics. The pump is annealed according to $P_n := P_0 + (P_{\mathrm{f}}-P_0) (n/N_{\mathrm{step}})^q$, where $n\in\{0,\dots,N_{\mathrm{step}}\}$ with $P_0:=0$, $P_{\mathrm{f}}:=2$, $q:=1$, and $N_{\mathrm{step}}:=100$.

At each outer integration step of size $\Delta t:=\num{0.1}$, independent Gaussian process noise is applied to both quadratures. For each oscillator, the noise amplitude is proportional to $\sqrt{c_k^2+s_k^2+1/2}$ and to $\sqrt{\Delta t}$, with noise-strength parameter \num{0.1}. The Ising interaction is subsequently injected into the in-phase quadrature through a feedback term proportional to $\sum_j J_{kj}c_j$, with interaction-injection strength \num{0.1}. For each outer step, the deterministic oscillator dynamics are integrated using a second-order Runge-Kutta (Heun) method with $N_{\mathrm{RK}}:=20$ inner steps, corresponding to an inner step size $\Delta t/N_{\mathrm{RK}}=\num{0.005}$. After the final time step, the spin configuration is obtained by reading out the sign of the in-phase quadrature, \ie, $\sigma_k=+1$ for $c_k>0$ and $\sigma_k=-1$ otherwise.

For the simulator, we consider the same Ising model as for the hardware, including reduced number of time slots, \extref{eqn:Tm}, auxiliary spins for the linear term removal and rounded coefficients, \extref{eqn:J:round}. We also employ the same repair heuristic. Since the simulator has no hard limits on the number of spins, the Ising problem is solved just once without extending it to multiple uncoupled block-diagonal copies as on the hardware. One run comprises \num{1000} simulator executions. For each run, the postprocessed result with the best objective is chosen as the outcome. We do not apply any form of solution filtering unlike the hardware. However, if numerical instabilities occur and the quadratures attain non-finite numerical values, we consider the simulator execution as failed and do not attempt to repeat or recover it.

All experiments have been conducted on an Intel i9-13950HX CPU with 24 physical cores and 32 logical processors.

\subsection{Adaptive Bulk Search}

For \gls{ABS}, we use the time-slot cutoff $T_m(l)$, \extref{eqn:Tm}, with $l=\num{2.0}$. In the \gls{ABS} model construction, variables associated with time slots beyond the number $J_m$ of jobs eligible for machine $m$ are fixed to zero. Equivalently, the number of active time slots on machine $m$ is $T_m^{\mathrm{ABS}}(l) := \min \{ J_m, T_m(l) \}$. Consequently, the number of active \gls{ABS} decision variables is
\begin{align} \label{eqn:D:ABS}
    D_{\mathrm{ABS}} := D(T_m^{\mathrm{ABS}}(l=\num{2.0}))
\end{align}
This number is shown in \cref{fig:num_vars}.

The \gls{ABS} solver is a heuristic configured with a solver-internal search-time limit $t_{\mathrm{max}}$. For the benchmarks, we report the wall-clock time at which the incumbent solution returned by the solver was found. Due to the termination and synchronization behavior of \gls{ABS}, this reported runtime can slightly exceed $t_{\mathrm{max}}$.

We use different penalty weights $\lambda_1:=\lambda_2:=\lambda_3 \in \{\num{1e3},\num{1e7}\}$ and different time limits $t_{\mathrm{max}} \in \{\SI{600}{\second}, \SI{1800}{\second}\}$ for individual instances as listed in \cref{tab:abs-penalties}.

\begin{table}[ht!]
\centering
\caption{Penalty weights $\lambda_1:=\lambda_2:=\lambda_3$ and time limits $t_{\mathrm{max}}$ used in the \gls{ABS} experiments.}
\label{tab:abs-penalties}
\begin{tabular}{p{0.6\linewidth}cc}
\toprule
Instance indices & $\lambda_1:=\lambda_2:=\lambda_3$ & $t_{\mathrm{max}}$ \\
\midrule
28, 35--36, 43, 59, 63, 68 & $\num{1e3}$ & \SI{600}{\second} \\
55, 60--61, 69, 77, 82, 88--89, 107, 109, 127, 133--134, 142--143, 149, 152, 159, 165, 167--168, 180, 182 & $\num{1e3}$ & \SI{1800}{\second} \\
147, 156, 171, 177, 186, 188 & $\num{1e7}$ & \SI{600}{\second} \\
\bottomrule
\end{tabular}
\end{table}

We use the GPU-based implementation from QUBO++~\cite{qubopp2026}. While the details of the implementation are confidential, the algorithm follows the ideas from Refs.~\cite{nakano2023,nakano2025}. All experiments have been conducted on a workstation equipped with two Intel Xeon Platinum 8592+ CPUs with 64 cores each (128 cores in total) and 4 NVIDIA H200 NVL. 

\subsection{Gurobi}

We use Gurobi Optimizer version 12.0.2 running on Intel Xeon Platinum 8275CL CPU with 8 physical cores and 16 logical processors. We set a maximum time limit of \SI{10800}{\second}.

\appsection{Expected Objective} \label{app:expected qubo energy}

In \cref{app:configuration}, we motivate the choice of the number of time slots per machine based on the average number of jobs per machine, $J/M$. In this section, we provide a mathematical justification for this choice by evaluating the expected \gls{PAS} objective under the randomized instance-generation procedure described in \cref{app:instances}. We show that, provided the machine-eligibility constraints permit such an assignment, the expected objective is minimized by using all available machines and distributing the jobs as evenly as possible among them.

For a fixed feasible \gls{PAS} schedule, let $\mathcal{J}_m \subseteq \mathcal{J}$ denote the set of jobs assigned to machine $m \in \mathcal{M}$, let $n_m:=|\mathcal{J}_m|$ be the corresponding number of jobs, and let $M_{\mathrm{used}}$ denote the number of machines with $n_m>0$. Since every job is assigned exactly once, we have $\sum_{m\in\mathcal{M}}n_m=J$. Furthermore, all \gls{QUBO} penalty terms vanish, such that $O_{\mathrm{QUBO}}=O_{\mathrm{PAS}}$, \extref{eqn:QUBO_objective,eqn:PAS_objective}.

According to the instance-generation procedure in \cref{app:instances}, all processing times $p_j$, setup times $s_{i,j}$, and process values $v_{j,m}$ are drawn independently from the same uniform distribution with mean $\mu$ and variance $\sigma^2$. For a fixed feasible schedule chosen independently of these coefficients, the expected load-balancing contribution, \extref{eqn:O1}, is therefore $\mathbb{E}[O_1]=J\sigma^2+\mu^2\sum_{m\in\mathcal{M}}n_m^2$. Since every job contributes exactly one process value, the expected process-value contribution, \extref{eqn:O2}, becomes $\mathbb{E}[O_2]=-J\mu$. For the setup-time contribution, \extref{eqn:O3}, each used machine requires exactly $n_m-1$ transitions between consecutive jobs. Consequently, the expected total setup-time contribution is $\mathbb{E}[O_3]=(J-M_{\mathrm{used}})\mu$. Combining all three contributions yields the expected objective
\begin{align}
    \mathbb{E}[O_{\mathrm{QUBO}}]=J\sigma^2+\mu^2\sum_{m\in\mathcal{M}}n_m^2-\mu M_{\mathrm{used}}.
\end{align}
We now determine the assignment that minimizes this expectation. Consider two machines $a$ and $b$ with $n_a\geq n_b+2$. Moving one job from machine $a$ to machine $b$ changes the numbers of assigned jobs to $n_a-1$ and $n_b+1$, respectively. Provided that this reassignment is eligible, the resulting change in the expected objective is
\begin{align}
    \Delta\mathbb{E}[O_{\mathrm{QUBO}}]&=\mu^2\left[(n_a-1)^2+(n_b+1)^2-n_a^2-n_b^2\right]-\mu I_{b}\\
    &=-2\mu^2(n_a-n_b-1)-\mu I_{b}<0,\nonumber
\end{align}
where $I_{b}$ equals one if machine $b$ was previously unused ($n_b=0$) and zero otherwise ($n_b>0$). The inequality follows from $\mu>0$ and $n_a-n_b\geq 2$. Thus, any assignment with two machine loads differing by at least two jobs can be improved by redistributing one job, provided that the reassignment is feasible.

For the unrestricted assignment problem with $J\geq M$, this also proves that every machine is used at the minimum: if a machine were unused, at least one other machine would contain two or more jobs, allowing a strict reduction of the expected objective. Therefore, the minimizing assignment satisfies
\begin{align}
    n_m\in\left\{\left\lfloor\frac{J}{M}\right\rfloor,\left\lceil\frac{J}{M}\right\rceil\right\}
\end{align}
for every machine $m$. More precisely, writing $J=qM+r$ with $q:=\lfloor J/M\rfloor$ and $0\leq r<M$, the minimizing assignment consists of $M-r$ machines with $q$ jobs and $r$ machines with $q+1$ jobs. The corresponding minimum expected objective is
\begin{align}
    \min\mathbb{E}[O_{\mathrm{QUBO}}]=J\sigma^2+\mu^2\left[(M-r)q^2+r(q+1)^2\right]-\mu M.
\end{align}
This minimum is attainable under the \gls{PAS} machine-eligibility constraints whenever a corresponding balanced assignment exists. Otherwise, eligibility restrictions may prevent perfect balancing. Nevertheless, the expected objective favors distributing jobs approximately equally among the available machines. We therefore choose the time-slot cutoff $T_m(l)$, \extref{eqn:Tm}, based on the average number of jobs per machine $J/M$.

\appsection{Repair Heuristic} \label{app:repair heuristic}

The postprocessing algorithm is a deterministic, objective-aware heuristic that restores feasibility and reconstructs the schedule, which we refer to as the \emph{repair heuristic}. Its purpose is to transform a raw spin solution of the Ising model in \extref{eqn:CIM:H} into a feasible \gls{PAS} schedule. Rather than solving the full \gls{PAS} problem, the algorithm preserves the assignment and sequencing information contained in a candidate solution $x_{m,t,j}$ and repairs only those decisions for which the candidate solution provides ambiguous or conflicting information. The resulting heuristic is fast and deterministic. It first resolves a job-machine assignment and then reconstructs a linear job sequence independently for each machine using the raw time-slot variables as sequencing information. We first present these two steps and then conclude with numerical experiments.

\subsection{Job-Machine Assignment}

The first stage determines the job-machine assignment. For each job $j \in \mathcal{J}$, we extract the set of machines with positive raw support as $\mathcal{A}_{j} := \{m\in\mathcal{E}_j \mid a_{m,j}>0\}$ based on the raw support, that is, the number of active slot variables $a_{m,j} := \sum_{t\in\mathcal{T}_m} x_{m,t,j}$ for each machine $m \in \mathcal{E}_j$. Because a job must also be assigned when it has no raw support, all eligible machines are used as a fallback. Accordingly, the effective set of assignable machines is
\begin{align}
    \mathcal{A}'_j := \begin{cases} \mathcal{A}_{j}, & \text{if } |\mathcal{A}_{j}|>0, \\ \mathcal{E}_j, & \text{otherwise}\end{cases}
\end{align}
for each job $j$.

Following this initialization, the jobs $j \in \mathcal{J}$ are processed in ascending order of $|\mathcal{A}'_j|$. Ties are resolved by the smaller job index $j$. For each job, one machine $m \in \mathcal{E}_j$ is selected using a three-stage procedure.

Let $P_m$ and $n_m$ denote, respectively, the cumulative processing load and the number of jobs already assigned to machine $m$. We assign the initial values $P_m:=0$ and $n_m:=0$, respectively. In the first stage, we retain the machines with maximal raw support:
\begin{align}
    \mathcal{C}_j^{(1)} := \{ m \in \mathcal{A}'_j \mid a_{m,j} = \max_{m'\in\mathcal{A}'_j} a_{m',j} \}.
\end{align}
In the second stage, we retain the machines with the smallest marginal load-and-value contribution:
\begin{align}
\mathcal{C}_j^{(2)} := \{ m \in \mathcal{C}_j^{(1)} \mid \Delta_{m,j} = \min_{m'\in\mathcal{C}_j^{(1)}} \Delta_{m',j} \}
\end{align}
with $\Delta_{m,j} := (P_m+p_j)^2-P_m^2-v_{j,m}$. In the third stage, we retain the machines with the smallest number of previously assigned jobs:
\begin{align}
    \mathcal{C}_j^{(3)} = \{ m \in \mathcal{C}_j^{(2)} \mid n_m = \min_{m'\in\mathcal{C}_j^{(2)}} n_{m'} \}.
\end{align}

Finally, job $j$ is assigned to the machine with the smallest machine index
\begin{align}
    m_j := \min_{m\in\mathcal{C}_j^{(3)}} m
\end{align}
among the remaining candidates. After assigning job $j$, the corresponding values of $P_{m_j}$ and $n_{m_j}$ are updated according to $P_{m_j} \leftarrow P_{m_j} + p_j$ and $n_{m_j} \leftarrow n_{m_j} + 1$, respectively. Upon completion of the job-machine assignment procedure, every job $j \in \mathcal{J}$ is assigned to exactly one machine $m_j \in \mathcal{E}_j$.

\subsection{Time Slot Assignment}

In the second stage, the time slot assignment is performed independently for each machine $m \in \mathcal{M}$. For this purpose, we consider the set of jobs assigned to machine $m$, $\mathcal{J}_m:=\{j\in\mathcal{J} \mid m_j=m\}$, and define the raw slot options of each job $j \in \mathcal{J}_m$ as $\mathcal{T}_{m,j} := \{t\in\mathcal{T}_m \mid x_{m,t,j}=1\}$. These raw slot options are used to group the assigned jobs.

We first define the deferred set $\mathcal{R}_m:=\{j \in \mathcal{J}_m \mid \mathcal{T}_{m,j} = \emptyset \}$, which will contain all jobs without a raw slot option. In addition, initially empty raw slot groups $\mathcal{B}_{m,t}:=\emptyset$ are defined for all $t \in \mathcal{T}_m$. Every job $j\in\mathcal{J}_m$ with $|\mathcal{T}_{m,j}|=1$ is immediately placed in its corresponding group by setting $\mathcal{B}_{m,t} \leftarrow \mathcal{B}_{m,t} \cup \{j\}$. The remaining jobs, for which $|\mathcal{T}_{m,j}|>1$, are processed in ascending order of $|\mathcal{T}_{m,j}|$, with ties resolved by the smaller job index $j$.

Initially, the set of jobs that still require assignment to a raw slot group is $\hat{\mathcal{J}}_m := \{ j \in \mathcal{J}_m \mid |\mathcal{T}_{m,j}|>1 \}$. For each job $j \in \hat{\mathcal{J}}_m$, we first identify the raw slot options whose current groups contain the fewest jobs:
\begin{align}
    \mathcal{D}_{m,j}^{(1)} := \{ t \in \mathcal{T}_{m,j} \mid |\mathcal{B}_{m,t}| = \min_{\substack{t'\in\mathcal{T}_{m,j}}} |\mathcal{B}_{m,t'}| \}.
\end{align}

Among these options, we then identify the slots that occur in the raw slot-option sets of the fewest other unprocessed jobs:
\begin{align}
    \mathcal{D}_{m,j}^{(2)} := \{ t \in \mathcal{D}_{m,j}^{(1)} \mid |\hat{\mathcal{J}}_{m,t,j}| = \min_{\substack{t'\in\mathcal{D}_{m,j}^{(1)}}} |\hat{\mathcal{J}}_{m,t',j}| \}
\end{align}
with $\hat{\mathcal{J}}_{m,t,j} := \{ j' \in \hat{\mathcal{J}}_m \setminus \{j\} \mid t \in \mathcal{T}_{m,j'} \}$. If $\mathcal{D}_{m,j}^{(2)}=\{t\}$, the selection is unambiguous, and job $j$ is appended to the corresponding raw slot group such that $\mathcal{B}_{m,t} \leftarrow \mathcal{B}_{m,t} \cup \{j\}$. If $|\mathcal{D}_{m,j}^{(2)}|>1$, no raw slot group can be selected unambiguously. In this case, job $j$ is added to the deferred set such that $\mathcal{R}_{m} \leftarrow \mathcal{R}_{m} \cup \{j\}$. In either case, the processed job is removed from the set of jobs that still require assignment, that is $\hat{\mathcal{J}}_{m} \leftarrow \hat{\mathcal{J}}_{m} \setminus \{j\}$. Consequently, every job $j \in \mathcal{J}_m$ belongs to exactly one raw slot group $\mathcal{B}_{m,t}$ or to the deferred set $\mathcal{R}_m$.

The next step derives the final job order for machine $m$ from these sets. The raw slot groups $\mathcal{B}_{m,t}$ are traversed consecutively in a specified cyclic order, and each non-empty raw slot group is transformed into an ordered job group. Concatenating these ordered groups produces the final job sequence.

To determine the traversal order, we first select a starting time slot $t_0 \in \mathcal{T}_m$. If at least one slot is occupied and at least one slot is empty, determine the longest consecutive cyclic run of empty slots and choose $t_0$ as the first occupied slot immediately following this run. If several longest empty runs exist, choose the one whose following group has the smallest job index $\min_{j\in\mathcal B_{m,t}}j$. If all slots are occupied or empty, set the fallback $t_0=1$. The raw slot groups $\mathcal{B}_{m,t}$ are then traversed in the cyclic slot order $t_r = 1+ [(t_0-1+r)\bmod T_m]$ for $r \in \{0,\dots,T_m-1\}$. Empty groups are skipped.

It remains to specify how each raw job group is transformed into an ordered job group. Consider a non-empty raw job group $\mathcal{B}_{m,t}$ in the traversal order. Let $q \in \mathcal{J}_m$ denote the last job in the preceding non-empty raw slot group, provided that such a group exists. No predecessor is defined for the first non-empty raw slot group.

The first job $j_0 \in \mathcal{B}_{m,t}$ is selected by minimizing
\begin{align}
    j_0 = \argmin_{j \in \mathcal{B}_{m,t}} [ \phi_0(j) + \phi_1(j) ]
\end{align}
with
\begin{align}
    \phi_0(j) := \begin{cases} s_{q,j}, & \text{if a predecessor $q$ exists},\\ 0, & \text{otherwise}, \end{cases}
\end{align}
and
\begin{align}
    \phi_1(j) := \begin{cases} \displaystyle\min_{k\in \mathcal{B}_{m,t}\setminus\{j\}} s_{j,k}, & \text{if } \mathcal{B}_{m,t}\setminus\{j\}\neq\emptyset,\\ 0, & \text{otherwise}, \end{cases}
\end{align}
respectively. Ties are resolved by selecting the job with the smallest index.

Suppose that the partial order $j_0,\dots,j_{n-1}$ has been constructed and that its current last job is $j_{n-1}$. The next job is selected from the remaining jobs according to
\begin{align}
    j_n = \argmin_{j \in \mathcal{H} } [ s_{j_{n-1},j} + \phi_2(j) ]
\end{align}
with
\begin{align}
    \phi_2(j) := \begin{cases} \displaystyle\min_{k \in \mathcal{H}\setminus\{j\}} s_{j,k}, & \text{if $\mathcal{H}\setminus\{j\}\neq\emptyset$},\\ 0, & \text{otherwise},
\end{cases}
\end{align}
where $\mathcal{H} := \mathcal{B}_{m,t} \setminus \{j_0,\dots,j_{n-1}\}$. Again, ties are resolved by selecting the job with the smallest job index $j$. This procedure is repeated until all jobs in $\mathcal{B}_{m,t}$ have been ordered and $\mathcal{H}=\emptyset$. After all raw slot groups have been processed, the deferred jobs in $\mathcal{R}_m$ form the final closing group and are ordered using the same greedy procedure.

The complete job sequence is obtained by concatenating the ordered job sequences $\mathcal{B}_{m,t_0},\mathcal{B}_{m,t_1},\dots,\mathcal{R}_m$, which collectively contain all jobs $j \in \mathcal{J}_m$. Thus, every job is assigned to one eligible machine and appears exactly once in the final schedule.

\subsection{Numerical Experiments}

In the following, we further characterize the behavior of the repair heuristic through three complementary analyses. The first two analyses use data from the main benchmark experiments: we first assess the computational runtime of the repair heuristic within the physical \gls{CIM} workflow and then examine its effect on the results obtained with the \gls{CIM} simulator. The third analysis considers an additional random candidate experiment to assess how strongly the repaired solutions depend on the input.

\subsubsection{CIM Hardware Runtime}

\begin{figure}[ht!]
	\centering
	\includegraphics[]{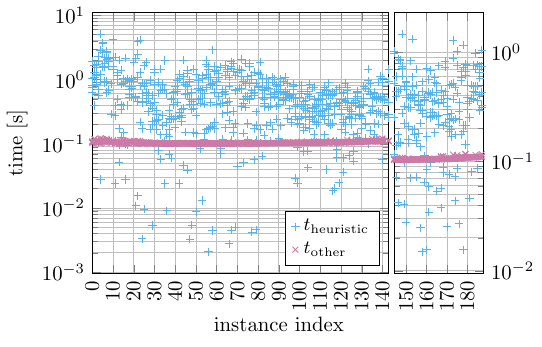}
	\caption{Runtime of the repair heuristic and runtime for all other postprocessing operations for the physical \gls{CIM} workflow. The plot distinguishes between small-value instances (left) and large-value instances (right).}
	\label{fig:heuristic_runtime}
\end{figure}

The total runtime of the \gls{CIM} hardware workflow, \extref{eqn:cim_total_time}, contains the contribution of the postprocessing $t_{\mathrm{post}} := t_{\mathrm{heuristic}} + t_{\mathrm{other}}$, which comprises the runtime of the heuristic $t_{\mathrm{heuristic}}$ and the time for all other postprocessing operations $t_{\mathrm{other}}$ such as processing the spin samples. These runtimes are reported in \cref{fig:heuristic_runtime}. 

We find that $t_{\mathrm{heuristic}}$ mostly dominates $t_{\mathrm{other}}$. Specifically, we observe $\bar{t}_{\mathrm{heuristic}}=\SI[separate-uncertainty=true]{0.583\pm0.562}{\second}$ and $\bar{t}_{\mathrm{other}}=\SI[separate-uncertainty=true]{0.105\pm0.004}{\second}$ across all feasible runs. 

The current implementation of the postprocessing procedure is experimental and has not been optimized for computational efficiency. Moreover, it includes operations used for experimental diagnostics that are not essential to the postprocessing itself. We therefore expect that both $t_{\mathrm{other}}$ and $t_{\mathrm{heuristic}}$ could be reduced through a more efficient implementation. The reported postprocessing runtimes should therefore be regarded as conservative estimates of the required computational overhead.

\begin{figure}[ht!]
	\centering
	\includegraphics[]{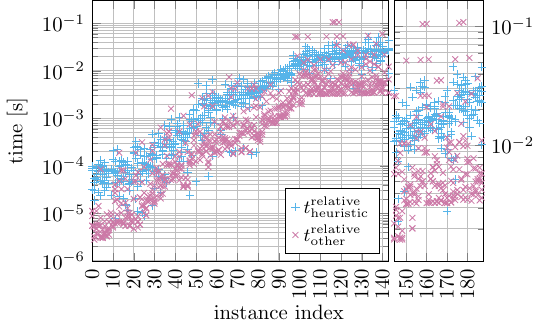}
	\caption{Runtime of the repair heuristic per retained solution candidate $t_{\mathrm{heuristic}}^{\mathrm{relative}}$ and runtime of all other postprocessing operations per retained solution candidate $t_{\mathrm{other}}^{\mathrm{relative}}$ for each \gls{CIM} hardware run. The plot distinguishes between small-value instances (left) and large-value instances (right).}
	\label{fig:heuristic_runtime_rel}
\end{figure}

As discussed in \extref{sec:solvers:cim hardware}, each \gls{CIM} hardware run produces $n_{\mathrm{total}}$ solution candidates, of which $n_{\mathrm{candidates}}\leq n_{\mathrm{total}}$ are retained by the monitor-problem quality filter and considered for further processing. The repair heuristic is applied only to these retained candidates. Consequently, the total heuristic runtime $t_{\mathrm{heuristic}}$ depends both on the number of retained candidates and on the computational cost of repairing an individual candidate. To separate these contributions, \cref{fig:heuristic_runtime_rel} shows the runtimes per retained candidate, $t_{\mathrm{heuristic}}^{\mathrm{relative}}:=t_{\mathrm{heuristic}}/n_{\mathrm{candidates}}$ and $t_{\mathrm{other}}^{\mathrm{relative}}:=t_{\mathrm{other}}/n_{\mathrm{candidates}}$, for each run. The corresponding values of $n_{\mathrm{total}}$ and $n_{\mathrm{candidates}}$ are reported in \cref{fig:num_sols}.

The per-candidate runtime of the repair heuristic and the runtime of all other postprocessing operations tend to increase with instance size. Across all feasible runs, we observe $\bar{t}_{\mathrm{heuristic}}^{\mathrm{relative}}=\SI[separate-uncertainty=true]{11.026\pm10.612}{\milli\second}$ and $\bar{t}_{\mathrm{other}}^{\mathrm{relative}}=\SI[separate-uncertainty=true]{5.494\pm12.326}{\milli\second}$, respectively.

\subsubsection{CIM Simulator}

\begin{figure}[ht!]
    \centering
	\includegraphics[]{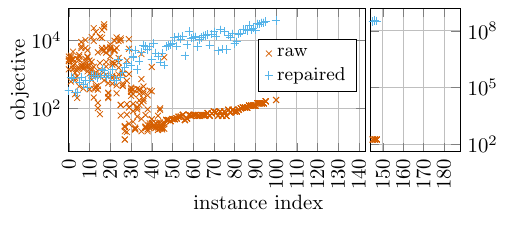}
	\caption{Comparison of the objectives from the raw spin values from the \gls{CIM} simulator and the objectives after the repair heuristic has been applied; in analogy to \extref{fig:pp:cim}. For the raw solution candidates, we evaluate $O_{\mathrm{QUBO}}$, \extref{eqn:QUBO_objective}, with the fixed reference choice $\lambda_1:=\lambda_2:=\lambda_3:=1$. After application of the repair heuristic, all penalty terms vanish and the resulting feasible schedules are evaluated using the application-level objective $O_{\mathrm{PAS}}$, \extref{eqn:PAS_objective}. The plot distinguishes between small-value instances (left) and large-value instances (right).}
	\label{fig:pp:sim}
\end{figure}

In \cref{fig:pp:sim}, we evaluate the influence of the repair heuristic for the \gls{CIM} simulator in analogy to the evaluation for the \gls{CIM} hardware, \extref{fig:pp:cim}. For each run of the simulator, \num{1000} candidate solutions are generated, and we only show the single candidate producing the best repaired solution. The raw candidates are evaluated using the \gls{QUBO} objective $O_{\mathrm{QUBO}}$, \extref{eqn:QUBO_objective}, with the fixed reference choice $\lambda_1:=\lambda_2:=\lambda_3:=1$, whereas the repaired candidates are evaluated using the application-level objective $O_{\mathrm{PAS}}$, \extref{eqn:PAS_objective}. The change between the raw and repaired values reflects both the elimination of constraint violations and any accompanying change in the application-level objective required to restore feasibility. Simulator runs leading to non-finite numerical values are non-informative and therefore cannot be repaired with the proposed heuristic; they are omitted from the plot.

We find that the \gls{CIM} simulator produces raw candidates with instance-dependent variability. For smaller instances, the raw reference values exhibit a comparatively broad spread, which progressively narrows for larger instances. Similar to the physical \gls{CIM}, the repaired solutions show a substantially smaller spread in their application-level objective values for each instance.

\subsubsection{Random Sampling}

To assess whether the repair heuristic derives solution quality from the candidate solution rather than predominantly from its deterministic reconstruction rules, we apply it to randomly sampled candidate vectors drawn independently from a fair Bernoulli distribution.

\begin{figure}[ht!]
	\centering
	\includegraphics[]{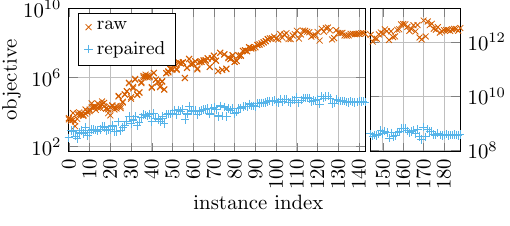}
		\caption{Comparison of raw random candidate vectors and the corresponding schedules obtained after applying the repair heuristic. For the raw candidates, we report the penalized \gls{QUBO} objective, \extref{eqn:QUBO_objective}, whereas the repaired schedules are evaluated using the application-level objective $O_{\mathrm{PAS}}$, \extref{eqn:PAS_objective}. The plot distinguishes between small-value instances (left) and large-value instances (right).}
	\label{fig:pp_rng}
\end{figure}

We first characterize the random candidates before and after feasibility restoration in the same manner as for the physical \gls{CIM} and the \gls{CIM} simulator. The raw random candidates are evaluated using the original \gls{QUBO} objective $O_{\mathrm{QUBO}}$, \extref{eqn:QUBO_objective}, with the fixed reference choice $\lambda_1:=\lambda_2:=\lambda_3:=1$. After application of the repair heuristic, all penalty terms vanish and the resulting feasible schedules are evaluated using the application-level objective $O_{\mathrm{PAS}}$, \extref{eqn:PAS_objective}. \Cref{fig:pp_rng} therefore provides the same characterization of the transition from a raw binary candidate to a feasible \gls{PAS} solution as \extref{fig:pp:cim} and \cref{fig:pp:sim}.

The comparison in \cref{fig:pp_rng} demonstrates the behavior of the repair pipeline for unstructured input candidates. We find that such candidates can also be repaired into a feasible schedule, as expected. To determine whether the final schedule quality is primarily determined by the repair heuristic or also by the information contained in its input, we next compare the repaired random candidates directly with the repaired candidates obtained from the physical \gls{CIM}. Since both sets of repaired solutions are feasible, this comparison is performed exclusively using the application-level objective $O_{\mathrm{PAS}}$.

\begin{figure}[ht!]
	\centering
    \begin{subfigure}{1.\textwidth}
    \centering
	\includegraphics[]{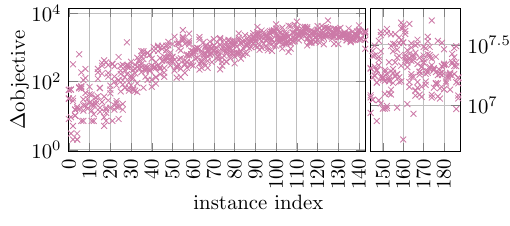}
    \caption{Comparisons with $\Delta\mathrm{objective}>0$, for which the \gls{CIM} yields the lower objective.}
    \label{fig:pp_rng:pos}
    \end{subfigure}
    \begin{subfigure}{1.\textwidth}
    \centering
	\includegraphics[]{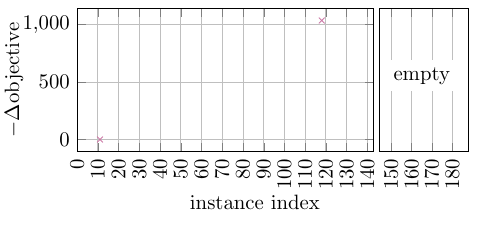}
	\caption{Comparisons with $\Delta\mathrm{objective}<0$, for which the random candidate yields the lower objective; the plotted values show the magnitude $-\Delta\mathrm{objective}$. The right side for large-value instances contains no data.}
    \label{fig:pp_rng:neg}
    \end{subfigure}
    \caption{Objective difference $\Delta\mathrm{objective}$, \cref{eqn:delta_obj_rng}, between the application-level objectives of repaired random candidates and repaired \gls{CIM} candidates for $n_{\mathrm{rsample}}=1$ random candidate per feasible \gls{CIM} run. The plot distinguishes between small-value instances (left) and large-value instances (right).}
    \label{fig:pp_rng_vs_cim}
\end{figure}

In \cref{fig:pp_rng_vs_cim}, we report the difference
\begin{align} \label{eqn:delta_obj_rng}
    \Delta\mathrm{objective} := O_{\mathrm{PAS}}^{\mathrm{RNG}} - O_{\mathrm{PAS}}^{\mathrm{CIM}}
\end{align}
between the application-level objectives of repaired schedules from random solutions $O_{\mathrm{PAS}}^{\mathrm{RNG}}$, \cref{fig:pp_rng}, and the application-level objectives of repaired schedules from \gls{CIM} solutions $O_{\mathrm{PAS}}^{\mathrm{CIM}}$, \extref{fig:pp:cim}. The objective difference is defined as positive if the objective of the \gls{CIM} solution is smaller. For each feasible \gls{CIM} run, we sample $n_{\mathrm{rsample}}=1$ random vector (and construct a repaired solution from it).

We observe two wins of randomly sampled candidates compared with \num{853} wins of the \gls{CIM}, with no ties. Thus, the repaired \gls{CIM} candidate yields the lower application-level objective in \num{853} of \num{855} comparisons. This indicates that the quality of the repaired schedule depends strongly on information contained in the candidate vector rather than predominantly on the deterministic reconstruction performed by the repair heuristic. To quantify the objective difference, we define the relative objective gap
\begin{align} \label{eqn:obj_gap_rng}
    G_{\mathrm{RNG}} := \frac{\Delta\mathrm{objective}}{O_{\mathrm{PAS}}^{\mathrm{RNG}}}
\end{align}
in analogy to \extref{eqn:obj_gap}. Across all feasible \gls{CIM} runs, we obtain $\bar{G}_{\mathrm{RNG}}=\num{0.06}\pm\num{0.05}$, where the uncertainty denotes one standard deviation across the run-level comparisons.

We next investigate whether selecting the best result from multiple independently sampled random candidates can close the mean objective gap. For each feasible \gls{CIM} run, we draw $\hat{n}_{\mathrm{rsample}}:=\num{1000}$ independent random candidates and repair each candidate separately. For every $n_{\mathrm{rsample}}\in\{1,\dots,\hat{n}_{\mathrm{rsample}}\}$, we retain the lowest objective among the first $n_{\mathrm{rsample}}$ repaired random candidates. This nested construction enables a consistent comparison across sampling numbers, with the $n_{\mathrm{rsample}}=1$ case coinciding with the comparison above.

\begin{figure}[ht!]
	\centering
    \begin{subfigure}{.45\textwidth}
    \centering
	\includegraphics[]{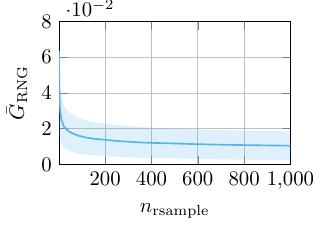}
    \caption{Mean relative objective gap $G_{\mathrm{RNG}}$, \cref{eqn:obj_gap_rng}, as a function of $n_{\mathrm{rsample}}$. The shaded area represents one standard deviation across all feasible \gls{CIM} runs.}
    \label{fig:pp_rng_vs_cim_n:gap}
    \end{subfigure}
    \hfill
    \begin{subfigure}{.45\textwidth}
    \centering
	\includegraphics[]{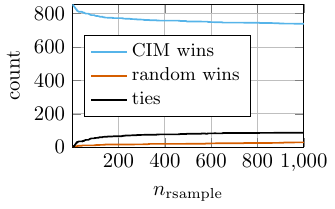}
    \caption{Numbers of \gls{CIM} wins, random wins, and ties as a function of $n_{\mathrm{rsample}}$, using the best repaired random candidate among the first $n_{\mathrm{rsample}}$ samples for each \gls{CIM} run.}
    \label{fig:pp_rng_vs_cim_n:scores}
    \end{subfigure}
    \caption{Performance of repaired random candidates relative to repaired \gls{CIM} candidates as the number of independently sampled random candidates $n_{\mathrm{rsample}}$ is increased. For each \gls{CIM} run, the comparison uses the best repaired random result among the first $n_{\mathrm{rsample}}$ candidates.}
    \label{fig:pp_rng_vs_cim_n}
\end{figure}

As shown in \cref{fig:pp_rng_vs_cim_n}, the gap decreases rapidly for small $n_{\mathrm{rsample}}$ and subsequently exhibits diminishing returns. Random sampling does not outperform the \gls{CIM} overall within the investigated range. At $n_{\mathrm{rsample}}=\num{1000}$, the \gls{CIM} yields the lower objective in \num{739} of \num{855} comparisons (86.4\%), while the random baseline yields the lower objective in \num{29} comparisons (3.4\%); \num{87} comparisons result in a tie (10.2\%). The corresponding mean relative objective gap is $\bar{G}_{\mathrm{RNG}}=\num{0.010}\pm\num{0.008}$. We can further refine this analysis by splitting it into two segments: smaller instances (index up to \num{50}) and larger instances (index \num{51} to \num{188}), as motivated by the results from \extref{sec:benchmark results}, where this border ($D_{\mathrm{CIM}} \approx \num{2000}$) marks a crossover point. We find that for the \num{221} runs on smaller instances, the \gls{CIM} wins \num{108} comparisons (48.9\%), the random baseline wins \num{26} comparisons (11.8\%), \num{87} comparisons result in a tie (39.4\%), and $\bar{G}_{\mathrm{RNG}}=\num{0.002}\pm\num{0.005}$. For the remaining \num{634} runs on larger instances (including both small-value and large-value instances), the \gls{CIM} wins \num{631} comparisons (99.5\%), the random baseline wins \num{3} comparisons (0.5\%), no comparisons result in a tie, and $\bar{G}_{\mathrm{RNG}}=\num{0.013}\pm\num{0.007}$.

Notably, the random baseline is allowed to select the best result from up to \num{1000} independently repaired candidates for each feasible \gls{CIM} run. Nevertheless, the \gls{CIM} retains the lower objective in the large majority of comparisons, especially for larger instances. The present experiment does not establish whether substantially larger random sample counts would eventually close the mean objective gap. Similarly, the experiment does not establish superiority over other structured classical candidate generators.

\appsection{Solver Runs} \label{app:runs}

For each solver–instance pair, we perform either a single run or multiple independent runs. Some runs fail for technical reasons, in which case no solution can be reported. Technically successful runs can result in either a feasible or an infeasible solution. \Cref{tab:instance-solver-runs} provides a detailed list of all run outcomes, while a summary is reported in \extref{tab:solver-run-summary}.

{\scriptsize
\setlength{\tabcolsep}{3.2pt}
\begin{longtable}{ccccc p{0.15\linewidth} p{0.15\linewidth} p{0.08\linewidth} p{0.24\linewidth}}
\caption{Run outcomes for every instance. For each instance, we list the index $i$, the number of jobs $J$, the number of machines $M$, the number of optimization variables $D_{\mathrm{full}}$, \extref{eqn:D:full,fig:instances}, and the decision variables $D_{\mathrm{CIM}}$ for the \gls{CIM} Ising model (excluding the auxiliary spins), \extref{eqn:D:CIM}. For each solver, the outcome counts are reported as feasible/completed/attempted. An entry ``---'' means no attempts at all. For the \gls{CIM} hardware and the \gls{CIM} simulator, we include the auxiliary-spin configuration ($J$ or $J+M$), \cref{tab:auxiliary-spin-choices,fig:num_spins}. For \gls{ABS}, we include the common penalty weights $\lambda_1:=\lambda_2:=\lambda_3$ and the time limit $t_{\mathrm{max}}$, \cref{tab:abs-penalties}, in the form of ($\lambda_1:=\lambda_2:=\lambda_3$, $t_{\mathrm{max}}$).}
\label{tab:instance-solver-runs}
\input{instancetable.tex}
\end{longtable}
}

The instance indices for which the respective solvers did not return any feasible solution are:
\begin{itemize}
    \item \Gls{CIM} hardware: 142, 188
    \item \Gls{CIM} simulator: 96--99, 101--144, 148--188
    \item \Gls{ABS}: 0--27, 29--34, 37--42, 44--54, 56--58, 62, 64--67, 70--76, 78--81, 83--87, 90--106, 108, 110--126, 128--132, 135--141, 144--146, 148--155, 157--170, 172--176, 178--185, 187
    \item Gurobi: 183
\end{itemize}
These indices include instances for which all attempted runs failed to produce a feasible result as well as instances for which no run was attempted. For example, instances \num{142} and \num{188} require more spins than the physical \gls{CIM} provides, \cref{app:instances}.

\begin{figure}[ht!]
	\centering
	\includegraphics[]{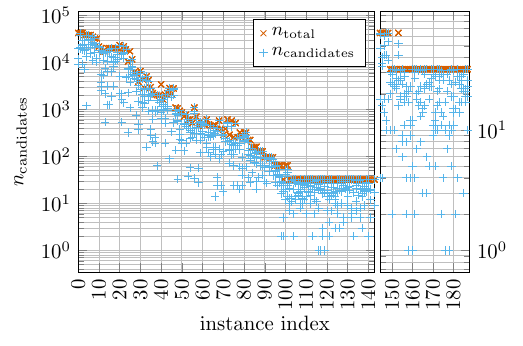}
	\caption{Number of solution candidates obtained from the \gls{CIM} hardware for each run. We show the total number of generated candidates $n_{\mathrm{total}}$ and the number of retained candidates $n_{\mathrm{candidates}}$ that pass the monitor-problem quality filter. The difference between the two quantities reflects candidates discarded by the filter. The plot distinguishes between small-value instances (left) and large-value instances (right).}
	\label{fig:num_sols}
\end{figure}

\begin{figure}[ht!]
	\centering
	\includegraphics[]{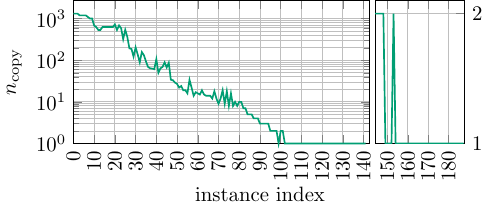}
	\caption{Number of embedded copies $n_{\mathrm{copy}}$ on the \gls{CIM} hardware for each instance. The plot distinguishes between small-value instances (left) and large-value instances (right).}
	\label{fig:num_copies}
\end{figure}

As discussed in \extref{sec:solvers:cim hardware}, each \gls{CIM} hardware run produces a number of solution candidates, some of which are discarded based on the monitor-problem quality filter. \Cref{fig:num_sols} shows, for each run, the total number of generated solution candidates $n_{\mathrm{total}}$ and the number of retained candidates $n_{\mathrm{candidates}}\leq n_{\mathrm{total}}$ that pass this filter. The total number $n_{\mathrm{total}}=n_{\mathrm{copy}}n_{\mathrm{sample}}$ depends on the number of independent problem copies $n_{\mathrm{copy}}$ that can be embedded on the hardware, whereas $n_{\mathrm{candidates}}$ additionally reflects the outcome of the monitor-problem filter for the individual hardware samples. The number of embedded instance copies per instance is shown in \cref{fig:num_copies}.

%% file: instancetable.tex
\\
\toprule
$i$ & $J$ & $M$ & $D_{\mathrm{full}}$ & $D_{\mathrm{CIM}}$ & \gls{CIM} & \gls{CIM} sim & Gurobi & \gls{ABS} \\
\midrule
\endfirsthead
\multicolumn{9}{c}{\tablename\ \thetable\ continued}\\
\toprule
$i$ & $J$ & $M$ & $D_{\mathrm{full}}$ & $D_{\mathrm{CIM}}$ & \gls{CIM} & \gls{CIM} sim & Gurobi & \gls{ABS} \\
\midrule
\endhead
\midrule
\multicolumn{9}{r}{Continued on next page}\\
\endfoot
\bottomrule
\endlastfoot
0 & 6 & 2 & \num{32} & \num{32} & 5/5/5 ($J$) & 5/5/5 ($J$) & 1/1/1 & --- \\
1 & 6 & 2 & \num{32} & \num{32} & 4/4/5 ($J$) & 5/5/5 ($J$) & 1/1/1 & --- \\
2 & 6 & 2 & \num{34} & \num{32} & 5/5/5 ($J$) & 5/5/5 ($J$) & 1/1/1 & --- \\
3 & 6 & 2 & \num{41} & \num{36} & 4/4/5 ($J$) & 5/5/5 ($J$) & 1/1/1 & --- \\
4 & 6 & 2 & \num{41} & \num{36} & 5/5/5 ($J$) & 5/5/5 ($J$) & 1/1/1 & --- \\
5 & 6 & 2 & \num{45} & \num{36} & 5/5/5 ($J$) & 5/5/5 ($J$) & 1/1/1 & --- \\
6 & 6 & 2 & \num{45} & \num{36} & 5/5/5 ($J$) & 5/5/5 ($J$) & 1/1/1 & --- \\
7 & 6 & 2 & \num{50} & \num{40} & 5/5/5 ($J$) & 5/5/5 ($J$) & 1/1/1 & --- \\
8 & 6 & 2 & \num{61} & \num{44} & 4/4/5 ($J$) & 5/5/5 ($J$) & 1/1/1 & --- \\
9 & 6 & 2 & \num{61} & \num{44} & 2/2/5 ($J$) & 5/5/5 ($J$) & 1/1/1 & --- \\
10 & 8 & 2 & \num{65} & \num{66} & 4/4/5 ($J$) & 5/5/5 ($J$) & 1/1/1 & --- \\
11 & 8 & 2 & \num{72} & \num{72} & 5/5/5 ($J$) & 5/5/5 ($J$) & 1/1/1 & --- \\
12 & 10 & 2 & \num{74} & \num{84} & 4/4/5 ($J$) & 5/5/5 ($J$) & 1/1/1 & --- \\
13 & 10 & 2 & \num{74} & \num{84} & 4/4/5 ($J$) & 5/5/5 ($J$) & 1/1/1 & --- \\
14 & 8 & 2 & \num{74} & \num{72} & 5/5/5 ($J$) & 5/5/5 ($J$) & 1/1/1 & --- \\
15 & 8 & 2 & \num{74} & \num{72} & 4/4/5 ($J$) & 5/5/5 ($J$) & 1/1/1 & --- \\
16 & 8 & 2 & \num{74} & \num{72} & 4/4/5 ($J$) & 5/5/5 ($J$) & 1/1/1 & --- \\
17 & 8 & 2 & \num{74} & \num{72} & 4/4/5 ($J$) & 5/5/5 ($J$) & 1/1/1 & --- \\
18 & 8 & 2 & \num{74} & \num{72} & 5/5/5 ($J$) & 5/5/5 ($J$) & 1/1/1 & --- \\
19 & 8 & 2 & \num{74} & \num{72} & 4/4/5 ($J$) & 5/5/5 ($J$) & 1/1/1 & --- \\
20 & 9 & 3 & \num{77} & \num{60} & 4/4/5 ($J$) & 5/5/5 ($J$) & 1/1/1 & --- \\
21 & 10 & 2 & \num{80} & \num{84} & 4/4/5 ($J$) & 5/5/5 ($J$) & 1/1/1 & --- \\
22 & 9 & 3 & \num{98} & \num{64} & 5/5/5 ($J$) & 5/5/5 ($J$) & 1/1/1 & --- \\
23 & 9 & 3 & \num{121} & \num{76} & 4/4/5 ($J$) & 5/5/5 ($J$) & 1/1/1 & --- \\
24 & 12 & 2 & \num{130} & \num{144} & 5/5/5 ($J$) & 5/5/5 ($J$) & 1/1/1 & --- \\
25 & 9 & 3 & \num{149} & \num{84} & 4/4/5 ($J$) & 5/5/5 ($J$) & 1/1/1 & --- \\
26 & 12 & 3 & \num{153} & \num{126} & 5/5/5 ($J$) & 5/5/5 ($J$) & 1/1/1 & --- \\
27 & 15 & 3 & \num{409} & \num{245} & 3/3/5 ($J$) & 5/5/5 ($J$) & 1/1/1 & --- \\
28 & 16 & 4 & \num{450} & \num{252} & 4/4/5 ($J$) & 5/5/5 ($J$) & 1/1/1 & 1/1/1 (\num{1e3}, \SI{600}{\second}) \\
29 & 21 & 3 & \num{509} & \num{390} & 5/5/5 ($J$) & 5/5/5 ($J$) & 1/1/1 & --- \\
30 & 18 & 6 & \num{547} & \num{228} & 5/5/5 ($J$) & 5/5/5 ($J$) & 1/1/1 & --- \\
31 & 20 & 4 & \num{603} & \num{343} & 4/4/5 ($J$) & 5/5/5 ($J$) & 1/1/1 & --- \\
32 & 24 & 4 & \num{902} & \num{540} & 4/4/5 ($J$) & 5/5/5 ($J$) & 1/1/1 & --- \\
33 & 18 & 6 & \num{949} & \num{300} & 4/4/5 ($J$) & 5/5/5 ($J$) & 1/1/1 & --- \\
34 & 24 & 8 & \num{1003} & \num{356} & 5/5/5 ($J$) & 5/5/5 ($J$) & 1/1/1 & --- \\
35 & 25 & 5 & \num{1103} & \num{511} & 5/5/5 ($J$) & 5/5/5 ($J$) & 1/1/1 & 1/1/1 (\num{1e3}, \SI{600}{\second}) \\
36 & 28 & 4 & \num{1195} & \num{690} & 4/4/5 ($J$) & 5/5/5 ($J$) & 1/1/1 & 1/1/1 (\num{1e3}, \SI{600}{\second}) \\
37 & 28 & 4 & \num{1421} & \num{750} & 5/5/5 ($J$) & 5/5/5 ($J$) & 1/1/1 & --- \\
38 & 28 & 4 & \num{1458} & \num{760} & 4/4/5 ($J$) & 5/5/5 ($J$) & 1/1/1 & --- \\
39 & 30 & 5 & \num{1519} & \num{783} & 4/4/5 ($J$) & 5/5/5 ($J$) & 1/1/1 & --- \\
40 & 24 & 8 & \num{1580} & \num{448} & 4/4/5 ($J$) & 5/5/5 ($J$) & 1/1/1 & --- \\
41 & 32 & 4 & \num{1630} & \num{960} & 4/4/5 ($J$) & 5/5/5 ($J$) & 1/1/1 & --- \\
42 & 30 & 6 & \num{1933} & \num{749} & 5/5/5 ($J$) & 5/5/5 ($J$) & 1/1/1 & --- \\
43 & 28 & 7 & \num{1951} & \num{690} & 4/4/5 ($J$) & 5/5/5 ($J$) & 1/1/1 & 1/1/1 (\num{1e3}, \SI{600}{\second}) \\
44 & 27 & 9 & \num{2012} & \num{536} & 5/5/5 ($J$) & 5/5/5 ($J$) & 1/1/1 & --- \\
45 & 28 & 7 & \num{2055} & \num{714} & 3/3/5 ($J$) & 5/5/5 ($J$) & 1/1/1 & --- \\
46 & 27 & 9 & \num{2092} & \num{544} & 5/5/5 ($J$) & 5/5/5 ($J$) & 1/1/1 & --- \\
47 & 45 & 9 & \num{4712} & \num{1428} & 5/5/5 ($J$) & 5/5/5 ($J$) & 1/1/1 & --- \\
48 & 45 & 9 & \num{4905} & \num{1463} & 4/4/5 ($J$) & 5/5/5 ($J$) & 1/1/1 & --- \\
49 & 42 & 7 & \num{5011} & \num{1683} & 4/4/5 ($J$) & 5/5/5 ($J$) & 1/1/1 & --- \\
50 & 48 & 8 & \num{5065} & \num{1809} & 4/4/5 ($J$) & 5/5/5 ($J$) & 1/1/1 & --- \\
51 & 48 & 6 & \num{5296} & \num{2136} & 3/3/5 ($J$) & 5/5/5 ($J$) & 1/1/1 & --- \\
52 & 50 & 10 & \num{8018} & \num{1974} & 4/4/5 ($J$) & 5/5/5 ($J$) & 1/1/1 & --- \\
53 & 56 & 8 & \num{8019} & \num{2530} & 5/5/5 ($J$) & 5/5/5 ($J$) & 1/1/1 & --- \\
54 & 56 & 8 & \num{8163} & \num{2550} & 4/4/5 ($J$) & 5/5/5 ($J$) & 1/1/1 & --- \\
55 & 64 & 8 & \num{8208} & \num{3024} & 5/5/5 ($J$) & 5/5/5 ($J$) & 1/1/1 & 1/1/1 (\num{1e3}, \SI{1800}{\second}) \\
56 & 45 & 15 & \num{8358} & \num{1408} & 5/5/5 ($J$) & 5/5/5 ($J$) & 1/1/1 & --- \\
57 & 50 & 10 & \num{9507} & \num{2149} & 4/4/5 ($J$) & 5/5/5 ($J$) & 1/1/1 & --- \\
58 & 64 & 8 & \num{10037} & \num{3396} & 5/5/5 ($J$) & 5/5/5 ($J$) & 1/1/1 & --- \\
59 & 60 & 10 & \num{10211} & \num{2853} & 5/5/5 ($J$) & 5/5/5 ($J$) & 1/1/1 & 1/1/1 (\num{1e3}, \SI{600}{\second}) \\
60 & 63 & 9 & \num{10503} & \num{3070} & 4/4/5 ($J$) & 5/5/5 ($J$) & 1/1/1 & 1/1/1 (\num{1e3}, \SI{1800}{\second}) \\
61 & 63 & 9 & \num{11106} & \num{3140} & 4/4/5 ($J$) & 5/5/5 ($J$) & 1/1/1 & 1/1/1 (\num{1e3}, \SI{1800}{\second}) \\
62 & 60 & 15 & \num{11897} & \num{2514} & 4/4/5 ($J$) & 5/5/5 ($J$) & 1/1/1 & --- \\
63 & 60 & 10 & \num{12257} & \num{3141} & 5/5/5 ($J$) & 5/5/5 ($J$) & 1/1/1 & 1/1/1 (\num{1e3}, \SI{600}{\second}) \\
64 & 63 & 9 & \num{12310} & \num{3320} & 5/5/5 ($J$) & 5/5/5 ($J$) & 1/1/1 & --- \\
65 & 63 & 9 & \num{12379} & \num{3330} & 5/5/5 ($J$) & 5/5/5 ($J$) & 1/1/1 & --- \\
66 & 63 & 9 & \num{12616} & \num{3360} & 5/5/5 ($J$) & 5/5/5 ($J$) & 1/1/1 & --- \\
67 & 72 & 9 & \num{12620} & \num{4008} & 5/5/5 ($J$) & 5/5/5 ($J$) & 1/1/1 & --- \\
68 & 60 & 15 & \num{12695} & \num{2598} & 5/5/5 ($J$) & 5/5/5 ($J$) & 1/1/1 & 1/1/1 (\num{1e3}, \SI{600}{\second}) \\
69 & 70 & 10 & \num{15417} & \num{3910} & 4/4/5 ($J$) & 5/5/5 ($J$) & 1/1/1 & 1/1/1 (\num{1e3}, \SI{1800}{\second}) \\
70 & 80 & 10 & \num{19024} & \num{5208} & 4/4/5 ($J$) & 5/5/5 ($J$) & 1/1/1 & --- \\
71 & 75 & 15 & \num{20119} & \num{3829} & 2/2/5 ($J$) & 5/5/5 ($J$) & 1/1/1 & --- \\
72 & 60 & 20 & \num{20414} & \num{2544} & 5/5/5 ($J$) & 5/5/5 ($J$) & 1/1/1 & --- \\
73 & 80 & 10 & \num{20591} & \num{5436} & 5/5/5 ($J$) & 5/5/5 ($J$) & 1/1/1 & --- \\
74 & 60 & 20 & \num{21341} & \num{2604} & 4/4/5 ($J$) & 5/5/5 ($J$) & 1/1/1 & --- \\
75 & 80 & 10 & \num{21891} & \num{5604} & 5/5/5 ($J$) & 5/5/5 ($J$) & 1/1/1 & --- \\
76 & 60 & 20 & \num{27091} & \num{2932} & 5/5/5 ($J$) & 5/5/5 ($J$) & 1/1/1 & --- \\
77 & 90 & 15 & \num{28056} & \num{5814} & 5/5/5 ($J$) & 5/5/5 ($J$) & 1/1/1 & 1/1/1 (\num{1e3}, \SI{1800}{\second}) \\
78 & 75 & 15 & \num{28229} & \num{4543} & 5/5/5 ($J$) & 5/5/5 ($J$) & 1/1/1 & --- \\
79 & 90 & 15 & \num{30685} & \num{6075} & 5/5/5 ($J$) & 5/5/5 ($J$) & 1/1/1 & --- \\
80 & 80 & 20 & \num{31585} & \num{4746} & 5/5/5 ($J$) & 5/5/5 ($J$) & 1/1/1 & --- \\
81 & 80 & 20 & \num{33202} & \num{4860} & 3/3/5 ($J$) & 5/5/5 ($J$) & 1/1/1 & --- \\
82 & 90 & 15 & \num{33334} & \num{6354} & 5/5/5 ($J$) & 5/5/5 ($J$) & 1/1/1 & 1/1/1 (\num{1e3}, \SI{1800}{\second}) \\
83 & 100 & 20 & \num{47732} & \num{6818} & 5/5/5 ($J$) & 5/5/5 ($J$) & 1/1/1 & --- \\
84 & 105 & 15 & \num{51219} & \num{8750} & 3/3/5 ($J$) & 5/5/5 ($J$) & 1/1/1 & --- \\
85 & 105 & 15 & \num{51713} & \num{8790} & 3/3/5 ($J$) & 5/5/5 ($J$) & 1/1/1 & --- \\
86 & 105 & 15 & \num{52047} & \num{8830} & 5/5/5 ($J$) & 5/5/5 ($J$) & 1/1/1 & --- \\
87 & 120 & 15 & \num{54400} & \num{10800} & 3/3/5 ($J$) & 5/5/5 ($J$) & 1/1/1 & --- \\
88 & 120 & 20 & \num{80018} & \num{11376} & 4/4/5 ($J$) & 5/5/5 ($J$) & 1/1/1 & 1/1/1 (\num{1e3}, \SI{1800}{\second}) \\
89 & 120 & 20 & \num{80536} & \num{11394} & 4/4/5 ($J$) & 5/5/5 ($J$) & 1/1/1 & 1/1/1 (\num{1e3}, \SI{1800}{\second}) \\
90 & 120 & 20 & \num{97768} & \num{12564} & 5/5/5 ($J$) & 5/5/5 ($J$) & 1/1/1 & --- \\
91 & 140 & 20 & \num{99008} & \num{14020} & 5/5/5 ($J$) & 5/5/5 ($J$) & 1/1/1 & --- \\
92 & 140 & 20 & \num{102297} & \num{14270} & 5/5/5 ($J$) & 5/5/5 ($J$) & 1/1/1 & --- \\
93 & 140 & 20 & \num{112419} & \num{14970} & 4/4/4 ($J$) & 5/5/5 ($J$) & 1/1/1 & --- \\
94 & 140 & 20 & \num{117511} & \num{15290} & 3/3/5 ($J$) & 5/5/5 ($J$) & 1/1/1 & --- \\
95 & 160 & 20 & \num{121932} & \num{18720} & 5/5/5 ($J$) & 5/5/5 ($J$) & 1/1/1 & --- \\
96 & 160 & 20 & \num{151556} & \num{20856} & 4/4/5 ($J$) & 0/0/5 ($J$) & 1/1/1 & --- \\
97 & 176 & 22 & \num{176148} & \num{23568} & 5/5/5 ($J+M$) & 0/0/4 ($J+M$) & 1/1/1 & --- \\
98 & 176 & 22 & \num{184948} & \num{24120} & 5/5/5 ($J+M$) & 0/0/4 ($J+M$) & 1/1/1 & --- \\
99 & 176 & 22 & \num{202727} & \num{25284} & 5/5/5 ($J+M$) & 0/0/3 ($J+M$) & 1/1/1 & --- \\
100 & 175 & 25 & \num{209734} & \num{22860} & 4/4/5 ($J+M$) & 3/3/3 ($J+M$) & 1/1/1 & --- \\
101 & 175 & 25 & \num{221383} & \num{23490} & 5/5/5 ($J+M$) & 0/0/4 ($J+M$) & 1/1/1 & --- \\
102 & 198 & 22 & \num{247252} & \num{30290} & 5/5/5 ($J+M$) & 0/0/4 ($J+M$) & 1/1/1 & --- \\
103 & 175 & 25 & \num{252787} & \num{25090} & 5/5/5 ($J+M$) & 0/0/4 ($J+M$) & 1/1/1 & --- \\
104 & 198 & 22 & \num{254110} & \num{30706} & 5/5/5 ($J+M$) & 0/0/4 ($J+M$) & 1/1/1 & --- \\
105 & 198 & 22 & \num{256848} & \num{30862} & 5/5/5 ($J+M$) & 0/0/3 ($J+M$) & 1/1/1 & --- \\
106 & 180 & 30 & \num{264656} & \num{25308} & 5/5/5 ($J+M$) & 0/0/4 ($J+M$) & 1/1/1 & --- \\
107 & 180 & 30 & \num{265940} & \num{25398} & 5/5/5 ($J+M$) & 0/0/4 ($J+M$) & 1/1/1 & 1/1/1 (\num{1e3}, \SI{1800}{\second}) \\
108 & 200 & 25 & \num{277068} & \num{31536} & 5/5/5 ($J+M$) & 0/0/3 ($J+M$) & 1/1/1 & --- \\
109 & 200 & 25 & \num{277311} & \num{31548} & 5/5/5 ($J+M$) & 0/0/3 ($J+M$) & 1/1/1 & 1/1/1 (\num{1e3}, \SI{1800}{\second}) \\
110 & 220 & 22 & \num{279383} & \num{37125} & 5/5/5 ($J+M$) & 0/0/4 ($J+M$) & 1/1/1 & --- \\
111 & 180 & 30 & \num{280021} & \num{26037} & 5/5/5 ($J+M$) & 0/0/4 ($J+M$) & 1/1/1 & --- \\
112 & 200 & 25 & \num{291269} & \num{32340} & 5/5/5 ($J+M$) & 0/0/4 ($J+M$) & 1/1/1 & --- \\
113 & 220 & 22 & \num{309301} & \num{39075} & 5/5/5 ($J+M$) & 0/0/4 ($J+M$) & 1/1/1 & --- \\
114 & 220 & 22 & \num{309334} & \num{39060} & 5/5/5 ($J+M$) & 0/0/3 ($J+M$) & 1/1/1 & --- \\
115 & 225 & 25 & \num{312721} & \num{36283} & 5/5/5 ($J+M$) & 0/0/4 ($J+M$) & 1/1/1 & --- \\
116 & 225 & 25 & \num{333603} & \num{37505} & 5/5/5 ($J+M$) & 0/0/4 ($J+M$) & 1/1/1 & --- \\
117 & 210 & 30 & \num{341587} & \num{31970} & 5/5/5 ($J+M$) & 0/0/4 ($J+M$) & 1/1/1 & --- \\
118 & 210 & 30 & \num{348760} & \num{32300} & 5/5/5 ($J+M$) & 0/0/4 ($J+M$) & 1/1/1 & --- \\
119 & 210 & 30 & \num{359858} & \num{32820} & 5/5/5 ($J+M$) & 0/0/3 ($J+M$) & 1/1/1 & --- \\
120 & 225 & 25 & \num{364261} & \num{39195} & 5/5/5 ($J+M$) & 0/0/3 ($J+M$) & 1/1/1 & --- \\
121 & 200 & 40 & \num{382702} & \num{27342} & 5/5/5 ($J+M$) & 0/0/4 ($J+M$) & 1/1/1 & --- \\
122 & 250 & 25 & \num{387745} & \num{46635} & 5/5/5 ($J+M$) & 0/0/4 ($J+M$) & 1/1/1 & --- \\
123 & 240 & 30 & \num{413569} & \num{42228} & 5/5/5 ($J+M$) & 0/0/3 ($J+M$) & 1/1/1 & --- \\
124 & 250 & 25 & \num{432351} & \num{49245} & 5/5/5 ($J+M$) & 0/0/3 ($J+M$) & 1/1/1 & --- \\
125 & 250 & 25 & \num{434880} & \num{49410} & 5/5/5 ($J+M$) & 0/0/3 ($J+M$) & 1/1/1 & --- \\
126 & 240 & 30 & \num{445315} & \num{43812} & 4/4/5 ($J+M$) & 0/0/3 ($J+M$) & 1/1/1 & --- \\
127 & 200 & 40 & \num{456958} & \num{29876} & 5/5/5 ($J+M$) & 0/0/4 ($J+M$) & 1/1/1 & 1/1/1 (\num{1e3}, \SI{1800}{\second}) \\
128 & 200 & 40 & \num{458391} & \num{29911} & 5/5/5 ($J+M$) & 0/0/3 ($J+M$) & 1/1/1 & --- \\
129 & 240 & 30 & \num{524912} & \num{47568} & 5/5/5 ($J+M$) & 0/0/3 ($J+M$) & 1/1/1 & --- \\
130 & 240 & 40 & \num{604490} & \num{44190} & 5/5/5 ($J+M$) & 0/0/3 ($J+M$) & 1/1/1 & --- \\
131 & 240 & 40 & \num{621701} & \num{44811} & 4/4/5 ($J+M$) & 0/0/4 ($J+M$) & 1/1/1 & --- \\
132 & 240 & 40 & \num{647176} & \num{45738} & 4/4/5 ($J+M$) & 0/0/4 ($J+M$) & 1/1/1 & --- \\
133 & 250 & 50 & \num{658889} & \num{40117} & 4/4/5 ($J+M$) & 0/0/3 ($J+M$) & 1/1/1 & 1/1/1 (\num{1e3}, \SI{1800}{\second}) \\
134 & 250 & 50 & \num{711549} & \num{41699} & 5/5/5 ($J+M$) & 0/0/4 ($J+M$) & 1/1/1 & 1/1/1 (\num{1e3}, \SI{1800}{\second}) \\
135 & 260 & 52 & \num{851759} & \num{46515} & 4/4/5 ($J+M$) & 0/0/3 ($J+M$) & 1/1/1 & --- \\
136 & 255 & 51 & \num{855200} & \num{46172} & 5/5/5 ($J+M$) & 0/0/3 ($J+M$) & 1/1/1 & --- \\
137 & 250 & 50 & \num{872828} & \num{46200} & 5/5/5 ($J+M$) & 0/0/4 ($J+M$) & 1/1/1 & --- \\
138 & 255 & 51 & \num{902440} & \num{47418} & 5/5/5 ($J+M$) & 0/0/3 ($J+M$) & 1/1/1 & --- \\
139 & 260 & 52 & \num{903824} & \num{47950} & 5/5/5 ($J+M$) & 0/0/3 ($J+M$) & 1/1/1 & --- \\
140 & 275 & 55 & \num{921495} & \num{49763} & 5/5/5 ($J+M$) & 0/0/3 ($J+M$) & 1/1/1 & --- \\
141 & 260 & 52 & \num{922257} & \num{48433} & 4/4/5 ($J+M$) & 0/0/4 ($J+M$) & 1/1/1 & --- \\
142 & 270 & 54 & \num{944743} & \num{49931} & --- & 0/0/3 ($J+M$) & 1/1/1 & 1/1/1 (\num{1e3}, \SI{1800}{\second}) \\
143 & 255 & 51 & \num{984620} & \num{49546} & 5/5/5 ($J+M$) & 0/0/4 ($J+M$) & 1/1/1 & 1/1/1 (\num{1e3}, \SI{1800}{\second}) \\
144 & 176 & 22 & \num{180411} & \num{23844} & 5/5/5 ($J+M$) & 0/0/4 ($J+M$) & 1/1/1 & --- \\
145 & 175 & 25 & \num{184095} & \num{21410} & 5/5/5 ($J+M$) & 3/3/3 ($J+M$) & 1/1/1 & --- \\
146 & 175 & 25 & \num{184423} & \num{21430} & 5/5/5 ($J+M$) & 4/4/4 ($J+M$) & 1/1/1 & --- \\
147 & 175 & 25 & \num{194681} & \num{22030} & 5/5/5 ($J+M$) & 4/4/4 ($J+M$) & 1/1/1 & 1/1/1 (\num{1e7}, \SI{600}{\second}) \\
148 & 176 & 22 & \num{195635} & \num{24828} & 5/5/5 ($J+M$) & 0/0/4 ($J+M$) & 1/1/1 & --- \\
149 & 198 & 22 & \num{204619} & \num{27547} & 5/5/5 ($J+M$) & 0/0/4 ($J+M$) & 1/1/1 & 0/1/1 (\num{1e3}, \SI{1800}{\second}) \\
150 & 176 & 22 & \num{210573} & \num{25788} & 5/5/5 ($J+M$) & 0/0/3 ($J+M$) & 1/1/1 & --- \\
151 & 198 & 22 & \num{241533} & \num{29939} & 5/5/5 ($J+M$) & 0/0/3 ($J+M$) & 1/1/1 & --- \\
152 & 198 & 22 & \num{245368} & \num{30160} & 5/5/5 ($J+M$) & 0/0/4 ($J+M$) & 1/1/1 & 0/1/1 (\num{1e3}, \SI{1800}{\second}) \\
153 & 180 & 30 & \num{248821} & \num{24543} & 5/5/5 ($J+M$) & 0/0/4 ($J+M$) & 1/1/1 & --- \\
154 & 200 & 25 & \num{258310} & \num{30456} & 5/5/5 ($J+M$) & 0/0/3 ($J+M$) & 1/1/1 & --- \\
155 & 180 & 30 & \num{260239} & \num{25101} & 5/5/5 ($J+M$) & 0/0/4 ($J+M$) & 1/1/1 & --- \\
156 & 180 & 30 & \num{260912} & \num{25146} & 5/5/5 ($J+M$) & 0/0/3 ($J+M$) & 1/1/1 & 1/1/1 (\num{1e7}, \SI{600}{\second}) \\
157 & 200 & 25 & \num{280551} & \num{31740} & 5/5/5 ($J+M$) & 0/0/4 ($J+M$) & 1/1/1 & --- \\
158 & 200 & 25 & \num{282033} & \num{31812} & 5/5/5 ($J+M$) & 0/0/3 ($J+M$) & 1/1/1 & --- \\
159 & 220 & 22 & \num{287933} & \num{37665} & 5/5/5 ($J+M$) & 0/0/4 ($J+M$) & 1/1/1 & 0/1/1 (\num{1e3}, \SI{1800}{\second}) \\
160 & 220 & 22 & \num{289195} & \num{37815} & 5/5/5 ($J+M$) & 0/0/3 ($J+M$) & 1/1/1 & --- \\
161 & 220 & 22 & \num{290773} & \num{37875} & 5/5/5 ($J+M$) & 0/0/4 ($J+M$) & 1/1/1 & --- \\
162 & 225 & 25 & \num{315352} & \num{36452} & 5/5/5 ($J+M$) & 0/0/4 ($J+M$) & 1/1/1 & --- \\
163 & 210 & 30 & \num{328379} & \num{31330} & 5/5/5 ($J+M$) & 0/0/4 ($J+M$) & 1/1/1 & --- \\
164 & 210 & 30 & \num{365294} & \num{33060} & 5/5/5 ($J+M$) & 0/0/4 ($J+M$) & 1/1/1 & --- \\
165 & 225 & 25 & \num{368306} & \num{39390} & 5/5/5 ($J+M$) & 0/0/4 ($J+M$) & 1/1/1 & 0/1/1 (\num{1e3}, \SI{1800}{\second}) \\
166 & 210 & 30 & \num{369624} & \num{33260} & 5/5/5 ($J+M$) & 0/0/3 ($J+M$) & 1/1/1 & --- \\
167 & 225 & 25 & \num{380295} & \num{40053} & 5/5/5 ($J+M$) & 0/0/4 ($J+M$) & 1/1/1 & 0/1/1 (\num{1e3}, \SI{1800}{\second}) \\
168 & 200 & 40 & \num{384844} & \num{27426} & 5/5/5 ($J+M$) & 0/0/3 ($J+M$) & 1/1/1 & 0/1/1 (\num{1e3}, \SI{1800}{\second}) \\
169 & 200 & 40 & \num{420036} & \num{28644} & 4/4/5 ($J+M$) & 0/0/4 ($J+M$) & 1/1/1 & --- \\
170 & 250 & 25 & \num{431971} & \num{49245} & 5/5/5 ($J+M$) & 0/0/3 ($J+M$) & 1/1/1 & --- \\
171 & 200 & 40 & \num{436294} & \num{29204} & 5/5/5 ($J+M$) & 0/0/3 ($J+M$) & 1/1/1 & 1/1/1 (\num{1e7}, \SI{600}{\second}) \\
172 & 240 & 30 & \num{448294} & \num{43968} & 5/5/5 ($J+M$) & 0/0/3 ($J+M$) & 1/1/1 & --- \\
173 & 240 & 30 & \num{501430} & \num{46464} & 5/5/5 ($J+M$) & 0/0/3 ($J+M$) & 1/1/1 & --- \\
174 & 240 & 30 & \num{503585} & \num{46596} & 5/5/5 ($J+M$) & 0/0/4 ($J+M$) & 1/1/1 & --- \\
175 & 240 & 40 & \num{593921} & \num{43803} & 4/4/5 ($J+M$) & 0/0/4 ($J+M$) & 1/1/1 & --- \\
176 & 240 & 40 & \num{612434} & \num{44478} & 4/4/5 ($J+M$) & 0/0/3 ($J+M$) & 1/1/1 & --- \\
177 & 240 & 40 & \num{619113} & \num{44739} & 4/4/5 ($J+M$) & 0/0/4 ($J+M$) & 1/1/1 & 1/1/1 (\num{1e7}, \SI{600}{\second}) \\
178 & 250 & 50 & \num{710261} & \num{41657} & 5/5/5 ($J+M$) & 0/0/3 ($J+M$) & 1/1/1 & --- \\
179 & 250 & 50 & \num{746368} & \num{42700} & 5/5/5 ($J+M$) & 0/0/4 ($J+M$) & 1/1/1 & --- \\
180 & 255 & 51 & \num{763290} & \num{43596} & 5/5/5 ($J+M$) & 0/0/4 ($J+M$) & 1/1/1 & 0/1/1 (\num{1e3}, \SI{1800}{\second}) \\
181 & 255 & 51 & \num{781123} & \num{44107} & 3/3/5 ($J+M$) & 0/0/3 ($J+M$) & 1/1/1 & --- \\
182 & 250 & 50 & \num{834690} & \num{45178} & 3/3/5 ($J+M$) & 0/0/4 ($J+M$) & 1/1/1 & 0/1/1 (\num{1e3}, \SI{1800}{\second}) \\
183 & 255 & 51 & \num{839986} & \num{45710} & 4/4/5 ($J+M$) & 0/0/3 ($J+M$) & 0/0/1 & --- \\
184 & 260 & 52 & \num{851327} & \num{46529} & 4/4/5 ($J+M$) & 0/0/4 ($J+M$) & 1/1/1 & --- \\
185 & 260 & 52 & \num{862060} & \num{46816} & 4/4/5 ($J+M$) & 0/0/3 ($J+M$) & 1/1/1 & --- \\
186 & 260 & 52 & \num{925195} & \num{48503} & 5/5/5 ($J+M$) & 0/0/3 ($J+M$) & 1/1/1 & 1/1/1 (\num{1e7}, \SI{600}{\second}) \\
187 & 265 & 53 & \num{933090} & \num{49168} & 5/5/5 ($J+M$) & 0/0/3 ($J+M$) & 1/1/1 & --- \\
188 & 265 & 53 & \num{962562} & \num{49938} & --- & 0/0/4 ($J+M$) & 1/1/1 & 1/1/1 (\num{1e7}, \SI{600}{\second}) \\